\documentclass[twocolumn]{aastex7}
\usepackage{threeparttable} 
\usepackage{graphicx}      
\usepackage{xcolor}   
\usepackage[dvipsnames]{xcolor}
\usepackage{xspace}
\usepackage{subfigure}
\usepackage{booktabs}
\usepackage{subcaption}
\usepackage{hyperref}
\usepackage{wrapfig}
\usepackage{sidecap}
\usepackage{float}
\usepackage{placeins}
\usepackage{capt-of} 
\usepackage{makecell}
\usepackage{multirow}

\definecolor{new_color}{HTML}{CF0000}
\definecolor{new_green}{HTML}{e69b1c}

\usepackage{amssymb, amsmath, mathtools}
\usepackage{natbib}
\usepackage{enumerate}

\usepackage{latexsym}
\usepackage[version=4]{mhchem} 
\usepackage{xspace}

\newcommand{\eureka}{\texttt{Eureka!}\xspace}

\graphicspath{{./}{Figures/}}

\newcommand{\planetname}{STORM~58}

\newcommand{\APL}{Johns Hopkins APL, 11100 Johns Hopkins Rd, Laurel, MD 20723, USA}
\newcommand{\UM}{Department of Astronomy, University of Michigan, Ann Arbor, MI 48109, USA}
\newcommand{\UTAstro}{Department of Astronomy, University of Texas at Austin, 2515 Speedway, Austin, TX 78712, USA}

\makeatletter\let\frontmatter@title@above=\relax\makeatother
\begin{document}

\shorttitle{Discovery of \planetname{} Candidate Occultations }
\shortauthors{Ashtari et al. }

\title{Storms are Brewing in Orion:\\ Discovery of Multiple Candidate Occultations around Super Jupiter \planetname{}}



\author[0000-0001-8943-9148]{Reza Ashtari}
\email{Reza.Ashtari@jhuapl.edu}
\affiliation{\APL}

\author[0000-0003-3008-1975]{Mikayla J. Wilson}\altaffiliation{NSF Graduate Research Fellow}
\affiliation{Department of Astronomy and Astrophysics, University of California, Santa Cruz, Santa Cruz, CA 95064, USA}
\email[]{}

\author[0000-0002-9521-9798]{Mary Anne Limbach}
\email{mlimbach@umich.edu}
\affiliation{\UM}

\author[0009-0004-7835-3356]{Matson Garza}
\email{}
\affiliation{Center for Astrophysics, Harvard \& Smithsonian, 60 Garden Street, Cambridge, MA 02138, USA}

\author[0000-0001-7246-5438]{Andrew Vanderburg}
\email{}
\affiliation{Center for Astrophysics, Harvard \& Smithsonian, 60 Garden Street, Cambridge, MA 02138, USA}

\author[0000-0003-2015-5029]{Allison M. McCarthy}
\affiliation{School of Physics, Trinity College Dublin, The University of Dublin, Dublin 2, Ireland}
\email{mccara45@tcd.ie}

\author[0000-0003-4557-414X]{Kyle Franson}
\altaffiliation{NHFP Sagan Fellow}
\affiliation{Department of Astronomy and Astrophysics, University of California, Santa Cruz, Santa Cruz, CA 95064, USA}
\email{kfranson@ucsc.edu}

\author[0009-0008-5864-9415]{Brooke Kotten}
\affiliation{\UM}
\email[]{bkotten@umich.edu}

\author[0000-0001-7615-6798]{James G. Rogers}
\affiliation{Institute of Astronomy, University of Cambridge, Madingley Road, Cambridge CB3 0HA, United Kingdom}
\email{}

\author[0009-0002-2901-8661]{Kaylee Barrera}
\email{kbarrera@fas.harvard.edu}
\affiliation{Center for Astrophysics, Harvard \& Smithsonian, 60 Garden Street, Cambridge, MA 02138, USA}

\author[orcid=0000-0003-1863-4960, sname={De Furio}]{Matthew De Furio}
\affiliation{\UTAstro}
\email{defurio@utexas.edu}

\author[0000-0002-7352-7941]{Kevin B. Stevenson}
\email{Kevin.Stevenson@jhuapl.edu}
\affiliation{\APL}

\author[orcid=0000-0001-7493-7419]{Melinda Soares-Furtado}
\affiliation{Department of Astronomy,  University of Wisconsin--Madison, 475 N.~Charter St., Madison, WI 53706, USA}
\affiliation{Department of Physics, University of Wisconsin--Madison, 1150 University Avenue Madison, WI 53706, USA}
\affiliation{Wisconsin Center for Origins Research, University of Wisconsin--Madison, 475 N Charter St, Madison, WI 53706, USA}
\email{mmsoares@wisc.edu}

\author[0000-0003-0489-1528]{Johanna M. Vos}
\affiliation{School of Physics, Trinity College Dublin, The University of Dublin, Dublin 2, Ireland}
\email{johanna.vos@tcd.ie}

\author[0000-0002-8399-472X]{Madyson G. Barber}
\email{madysonb@live.unc.edu}
\affiliation{Department of Physics and Astronomy, The University of North Carolina at Chapel Hill, Chapel Hill, NC 27599-3255, USA}

\author[orcid=0009-0000-5553-3291]{Maggie Ju}
\affiliation{Department of Physics, University of Wisconsin--Madison, 1150 University Avenue Madison, WI 53706, USA}
\affiliation{Wisconsin Center for Origins Research, University of Wisconsin--Madison, 475 N Charter St, Madison, WI 53706, USA}
\email{mju22@wisc.edu}

\author[0000-0003-3654-1602]{Andrew W. Mann}
\affiliation{Department of Physics and Astronomy, The University of North Carolina at Chapel Hill, Chapel Hill, NC 27599-3255, USA}
\email{awmann@unc.edu}

\accepted{for publication in \textit{The Astrophysical Journal Letters}}

\begin{abstract}

More than 6,000 exoplanets have been confirmed, yet no exomoon has achieved unambiguous confirmation. 
Planetary-mass objects that remain luminous from formation offer a promising route toward such a discovery, 
because their intrinsic emission allows transiting satellites to be detected directly.
\planetname{} is one such world: a young, $\sim8.5\,M_{\rm J}$ self-luminous planetary-mass member of the Orion Nebula Cluster (ONC). Among the objects monitored by the JWST program GO~8155, \planetname{} stood out because its light curve contains several prominent, high SNR, short-duration (1-2 hr), systematic dips consistent with transit-like events. In this Letter, we present the discovery of these transit-like signals and characterization of the planetary-mass host. We demonstrate the robustness of the signals across multiple reductions and investigate possible false-positive scenarios. 
We characterize the physical properties of the host planet, \planetname{}, and present several lines of evidence establishing it as a low-mass member of the ONC. We then assess the four visually identified occultation-like events with three statistical tests. All four receive statistical support as transit-like signals, with matched-filter significances of $4.1\sigma$, $10.0\sigma$, $23.8\sigma$, and $4.7\sigma$ for Events~A--D, respectively. We also conduct a blind search of the full GO~8155 sample, which demonstrates that \planetname{} is unique in that it exhibits multiple statistically significant transit-like events, motivating detailed investigation of these occultations.
\end{abstract}


\section{Introduction}
\label{sec:intro}

The detection and characterization of moons beyond the Solar System is a key goal of modern astronomy \citep{2014arXiv1405.1455K}, and the discovery of an exomoon would mark a historic milestone. 
In this work, we use the word "moon" when discussing a gravitationally-bound secondary orbiting a planet or planetary-mass object regardless of the primary itself being bound to a star.
\footnote{The IAU has not adopted a formal definition of a moon that requires a hierarchical star--planet--moon configuration. We therefore follow published usage for satellites of isolated or free-floating planetary-mass primaries, including candidate microlensing systems \citep{Bennett2014ApJ, 2016ApJ...826...90C, 2023MNRAS.520.5613S}, studies of moons surviving planetary ejection \citep{2007ApJ...668L.167D,2018ApJ...852...85H, 2019MNRAS.489.2323R, 2026ApJ...998..245H}, and studies of the detection or habitability of moons around isolated or free-floating planetary-mass hosts \citep{2021ApJ...918L..25L,2021IJAsB..20..300A,2023IJAsB..22..317R, 2025RAA....25f5014F,2026MNRAS.548ag243D}.}
In our Solar System, there are hundreds of known moons with remarkable diversity. Europa and Enceladus host subsurface oceans and active plumes \citep{2000Sci...289.1340K,2006Sci...311.1422H}, Io is the most volcanically active world in our solar system \citep{1979Sci...204..951S}, and Titan has a thick atmosphere and an active methane cycle, resembling the \ce{H2O} cycle on earth \citep{2006P&SS...54.1177A,2007Natur.445...61S}. These solar system examples demonstrate that moons can be geologically and chemically complex worlds. Even far from a star, or potentially in the absence of one, moons can still be warmed in part by tidal heating \citep{2013AsBio..13...18H,2021IJAsB..20..300A}. The architecture of moon systems can reveal clues about the dynamical and formation histories of their systems. For example, the architecture of the Galilean satellites of Jupiter points to formation within a circumplanetary disk \citep{1982Icar...52...14L,2002AJ....124.3404C}, whereas Earth's Moon is thought to have formed through a giant impact \citep{1999Icar..142..219A,2017NatGe..10...89R}, and Neptune's moon Triton was likely captured by the planet \citep{2006Natur.441..192A}. Earth's Moon may also have played an important role in damping long-term variations in Earth's obliquity \citep{1993Natur.361..615L}. Discovering and characterizing moons around other worlds outside our solar system is therefore essential for understanding planetary-system formation and evolution, satellite formation, and potentially habitable environments beyond the Solar System.

\subsection{The Long Search for an Exomoon}
Despite a tremendous amount of technological progress \citep{2013Natur.494..452B,2015ApJ...799..170C} and our discovery of thousands of exoplanets \citep{2025PSJ.....6..186C}, to date no exomoons have yet been confirmed. There has been more than a decade of searches for exomoon signatures around known transiting planets \citep{2012ApJ...750..115K} that have placed informative constraints on the absence of moons around short orbit period exoplanets \citep{2018AJ....155...36T}. These surveys have also produced a small number of intriguing but controversial candidates \citep{2018AJ....155...36T,2018A&A...617A..49R,2019ApJ...877L..15K,2020AJ....159..142T,2022NatAs...6..367K,2024NatAs...8..193H}. These surveys generally entail observations of stars for moon transits coupled with transit-timing and transit-duration variations, though transit-timing variations alone have also been used to identify possible candidates \citep{2021MNRAS.501.2378F,2020ApJ...900L..44K}. Other proposed exomoon search methods include looking for signatures of absorption by material associated with an orbiting moon \citep{2014ApJ...785L..30B}, searching for out-gassing signatures from volcanically active moons \citep{2019ApJ...885..168O}, and structures or gaps within circumplanetary ring systems \citep{2015ApJ...800..126K}. 

Young, self-luminous planets and free-floating planetary-mass objects (FFPs) provide an opportunity to use fundamentally different methods for exomoon detection. IR emission from young planetary-mass hosts and wide orbit exoplanets can often be observed directly. This enables exomoon searches that make use of observation of the planet's light, allowing the same techniques used to discover planets around stars to instead be applied to moons around planets. The formation histories of these self-luminous planets are likely diverse. Some directly imaged planets, including $\beta$~Pic~b and the HR~8799 planets, have planetary architectures that point towards planetary formation within the star's circumstellar disks \citep{2008Sci...322.1348M,2010Sci...329...57L,2020AJ....159...63B}. In contrast, some planets on wide orbits, such as 2M1207~b and WD~0806-661~b, likely formed through gravitational fragmentation \citep{2005MNRAS.364L..91L,2011ApJ...730L...9L}, more analogous to the normal star-forming process.

Similarly, some FFPs may have formed within circumstellar disks and subsequently been ejected through planet-planet scattering or interactions with another body in the system \citep{2016MNRAS.461L.107M,2025ApJ...991..132B}, whereas others may have formed as unusually low-mass outcomes of the normal star forming process \citep{2023Ap&SS.368...17M,2025ApJ...981L..34D}. The observed FFP population is therefore likely a mixture of both formation channels, with ejection contributing increasingly toward the lower-mass population, but with no sharp mass-cutoff boundary \citep{2023Ap&SS.368...17M,2025ApJ...981L..34D}.

The presence of a host star does not necessarily determine whether a planetary-mass world can form moons.
Planets formed within circumstellar disks are expected to develop circumplanetary disks (CPDs), as occurred for Jupiter and Saturn and as is now observed around young accreting planets such as PDS~70~c \citep{2002AJ....124.3404C,2003Icar..163..198M,2010ApJ...714.1052S,2021ApJ...916L...2B} and SR 12 c \citep{2022ApJ...930L...3W}. Planetary-mass objects formed through gravitational collapse are likewise born with CPDs \citep{2013A&A...558L...7J,2025AJ....170..127D,Garza2026}. Thus, although the host planet formation pathways may differ (e.g., within a circumstellar disk versus direct collapse of a low-mass core) the subsequent stage of satellite formation within a CPD should, to first order, proceed similarly for both planet formation pathways -- and therefore moon systems \citep{2006Natur.441..834C}. Consequently, we expect moon systems of FFPs will share important first-order properties with those of exoplanets that formed in disk. This expectation is likely most applicable to FFPs and wide-orbit exoplanets, whose moon-forming disks and Hill Spheres are not truncated by the gravitational influence of a nearby star \citep{2006MNRAS.373.1227D}.

Simulations predict that moons formed before the ejection of a planet often remain gravitationally bound. Numerical simulations find that the survival probability depends strongly on the moon's initial orbital separation, but for compact, close-in moons (similar to the Galilean-moons of Jupiter), calculations have found survival fractions of approximately 55\%-85\% during planet-planet scattering \citep{2018ApJ...852...85H,2019MNRAS.489.2323R}, or near 100\% survival of close in moons when scattering occurs from close stellar encounters \citep{2026arXiv260716402B}.

There has consequently been increasing interest in searching for moons around FFPs, directly imaged planets, and other self-luminous substellar objects that could enable us to probe the exomoon population. Gravitational microlensing is sensitive to moons around free floating planets and has detected a couple candidates \citep{Bennett2014ApJ,Miyazaki_2018}. The Euclid and Roman Space telescope microlensing surveys will substantially expand this search \citep{2022A&A...664A.136B}, with simulations predicting that Roman will be sensitive to some moons with masses comparable to the major satellites of the Solar System \citep{2025AJ....170..258L}. Similar calculations demonstrate sensitivity to moons around FFPs with Roman and the Chinese Space Station Telescope \citep{2025RAA....25f5014F}.

In the same way we directly image exoplanets, we can also attempt to directly image their moons. A tentative companion to DH~Tau~b was identified through high-contrast imaging \citep{2022MNRAS.516..391L}, motivating both broader searches and dedicated follow-up \citep{2026arXiv260324796L,2026AJ....171..362G}. Searches for direct thermal detection of tidally heated moons \citep{2013ApJ...769...98P,2024A&A...687A.125K} and spectroastrometric separation of unresolved planet-moon systems \citep{2024A&A...684A..72V} have also been proposed.

Radial velocity (RV) monitoring can search for the reflex motion that an exomoon induces in its self-luminous host. RV searches have been proposed for directly imaged planets \citep{2018AJ....156..184V} and have begun to place limits on companions to the HR~8799 planets, HR~7672~B, GQ~Lup~B, and $\beta$~Pic~b \citep{2021ApJ...922L...2V,2023AJ....165..113R,2024AJ....168..175H,2026MNRAS.549g1060K}. RV observations have already begun to reveal massive companions to substellar objects in hierarchical triple systems, including the close brown-dwarf binary Gl~229~Bab \citep{2024Natur.634.1070X} and a planetary-mass gas giant companion to the brown dwarf CD-35~2722~B \citep{2026Natur.655..865H}. High-precision relative astrometry is also a promising exomoon search technique for directly imaged exoplanets \citep{2025ApJ...991L..44W,2026A&A...705A.216W,2026A&A...705A.217K,2026AJ....171..197M}.

\subsection{Watching Worlds Occult Worlds}

A particularly direct approach to search for exomoons is to monitor the light curve of self-luminous planets directly for the transit of a moon across the host itself \citep{2016A&A...588A..34H}. 
Initial searches using this method have been conducted from the ground around brown dwarfs and isolated planetary-mass objects \citep{2022AJ....163..253T,2022AJ....164..252T}, followed by higher-precision monitoring with Spitzer \citep{2017MNRAS.464.2687H,2021ApJ...918L..25L,2024AJ....168...54L}. JWST has since enabled searches around some of the coldest and lowest-luminosity FFPs \citep{2025AJ....170..357W, Kotten_2026_ExoIo}, while observations of somewhat more massive brown dwarfs have demonstrated sensitivity to satellites smaller than Io \citep{2025ApJ...992L..16H}. Continuous JWST monitoring of $\beta$~Pic~b has further demonstrated that high-precision time-series photometry can be recovered for a directly imaged planet at a separation comparable to those of the Solar System's giant planets \citep{2026arXiv260713133Z}, with sensitivity to $\sim$Earth-sized moons. Future reflected-light observatories such as the Habitable Worlds Observatory could ultimately search for Earth-Moon analogs and for habitable zone moons orbiting giant planets using this method but in reflected light \citep{2024AJ....168...57L,2026AJ....171..201L}.

Young, densely populated star-forming regions are ideal environments in which to search for transiting exomoons, and are readily accessible with current space-based IR observatories. The light curves of dozens of young planetary-mass worlds with JWST (e.g., this GO~8155 program) and potentially hundreds with Roman \citep{2023PASP..135a4401L,2024arXiv240601492S, Narayan2026} can be monitored for transits simultaneously in young clusters. Such observations mirror large-scale, space-based optical transit surveys of stars, but instead target planetary-mass worlds. In this work, we present the discovery and statistical significance of four transit-like events in the light curve of \planetname{}, a planetary-mass object in the GO~8155 dataset.

\section{Observations}

In this paper, we present JWST photometric light curves extracted from the wide-field GO 8155 time-series observations of the Orion Nebula Cluster (ONC). The observations consist of two 18\,hr stares with a 29.5\,hr gap, and were conducted with the JWST NIRCam instrument. Light curves were obtained in two filters (F162M and F250M), with a 64~s cadence. The details of the observational setup are reported in \citet{Limbach2026}.

Sources were identified independently in F162M and F250M and assigned STORM catalog identifiers, with the F162M field-of-view being the quadrant within the F250M field containing the Trapezium Cluster (shown in Figure 2 of \citealt{Limbach2026}). The primary unsaturated survey sample is comprised of 53 sources in the $64'' \times 64''$ F162M field and 252 sources in $128'' \times 128''$ F250M field; an additional 66 and 231 sources,
respectively, were identified as saturated and were not included in the
uniform unsaturated-source analysis. The events associated with \planetname{} were first identified in survey-wide exploratory light curves produced with the optimized \eureka pipeline, then generated with the \texttt{OMG} pipeline and independent PSF-based reductions and inspected for variability, flares, dippers, and transit-events \citep{Limbach2026}. Among this population of objects, \planetname{} stood-out with a light curve that contained several remarkable high S/N, short-duration features in simultaneous F162M and F250M observations. These distinctive transit-like events motivated the target-specific reductions, vetting, and statistical analyses presented herein.

\subsection{\planetname{}}

\planetname{} is the focus of this study. The source was first cataloged by \cite{2024AJ....168..230L} as ONC~J083.81688$-$005.39186 and is listed as a ``point source substellar candidate," with fluxes reported in six photometric bands. To our knowledge, there are no prior reports of this object in the literature, although there is ground-based AO imaging of the source going back to at least the early 2000s as it lies near the Trapezium stars often used for astrometric calibration \citep{Kyle}. It is not detected in archival HST data \citep{GennaroRobberto2020}. The source identifiers and astrometric positions reported by \citet{2024AJ....168..230L} and \citet{Kyle} (both from the GTO~1256 data, but independently measured) are summarized in \autoref{tab:storm58_coordinates}.

\begin{deluxetable}{lcc}
\tablecaption{
Identifiers and coordinates for \planetname{}.
\label{tab:storm58_coordinates}
}
\tablehead{
\colhead{Source Name} &
\colhead{R.A. ($^\circ$)} &
\colhead{Decl. ($^\circ$)}
}
\startdata
ONC~J083.81688$-$005.39186\tablenotemark{*}
& 83.816888
& $-5.391862$ \\
\planetname{}\tablenotemark{**}
& 83.81688914	
& $-5.39186210$ \\
\enddata
\tablenotetext{}{
\textsuperscript{*}\citet{2024AJ....168..230L};
\textsuperscript{**}\citet{Kyle}.
}
\end{deluxetable}

Although $\theta^{1}$~Ori\,C is not the closest star to \planetname{}, its high luminosity makes it one of the most important influences on the system because it irradiates \planetname{} with substantial XUV flux \citep{James}.
\planetname{} lies at a projected separation of $3860\pm24$~AU from the $\sim 30~M_\odot$ O-type star, $\theta^{1}$~Ori\,C, which is the brightest star (V = 5.1\,mag, K = 4.4\,mag) in the Trapezium cluster at the center of the ONC. We compute the projected separation between \planetname{} and the O-type $\theta^{1}$~Ori\,C star using two methods. First, we measure their positions directly in the GO~8155 F162M detector frame. Because the core of $\theta^{1}$~Ori\,C is saturated, we estimate its detector position by triangulating the intersection of its diffraction spikes in \texttt{SAOImageDS9}. The x-y centroid of \planetname{} is measured directly. We then calculate the detector space separation in pixels, adopting the NIRCam short-wavelength pixel scale of $0.031''$/pixel and a distance of 390$\pm$2\,pc \citep{2022A&A...657A.131M,Limbach2026}, which resulted in a projected separation of $3860\pm24$\,AU, where the uncertainty corresponds to two pixels. As an independent check, we calculate the angular separation using the Gaia DR3 coordinates of $\theta^{1}$~Ori\,C and the coordinates of \planetname{} measured from the GO~1256 observations \citep{Limbach2026}. This method yielded a projected separation of 3875\,AU, consistent with the detector-space measurement within $1\sigma$. We adopt the detector-space value because both source positions were measured contemporaneously within the same GO~8155 dataset, minimizing potential cross-dataset astrometric systematics.

\begin{figure*}
    \centering
    \includegraphics[width=\textwidth]{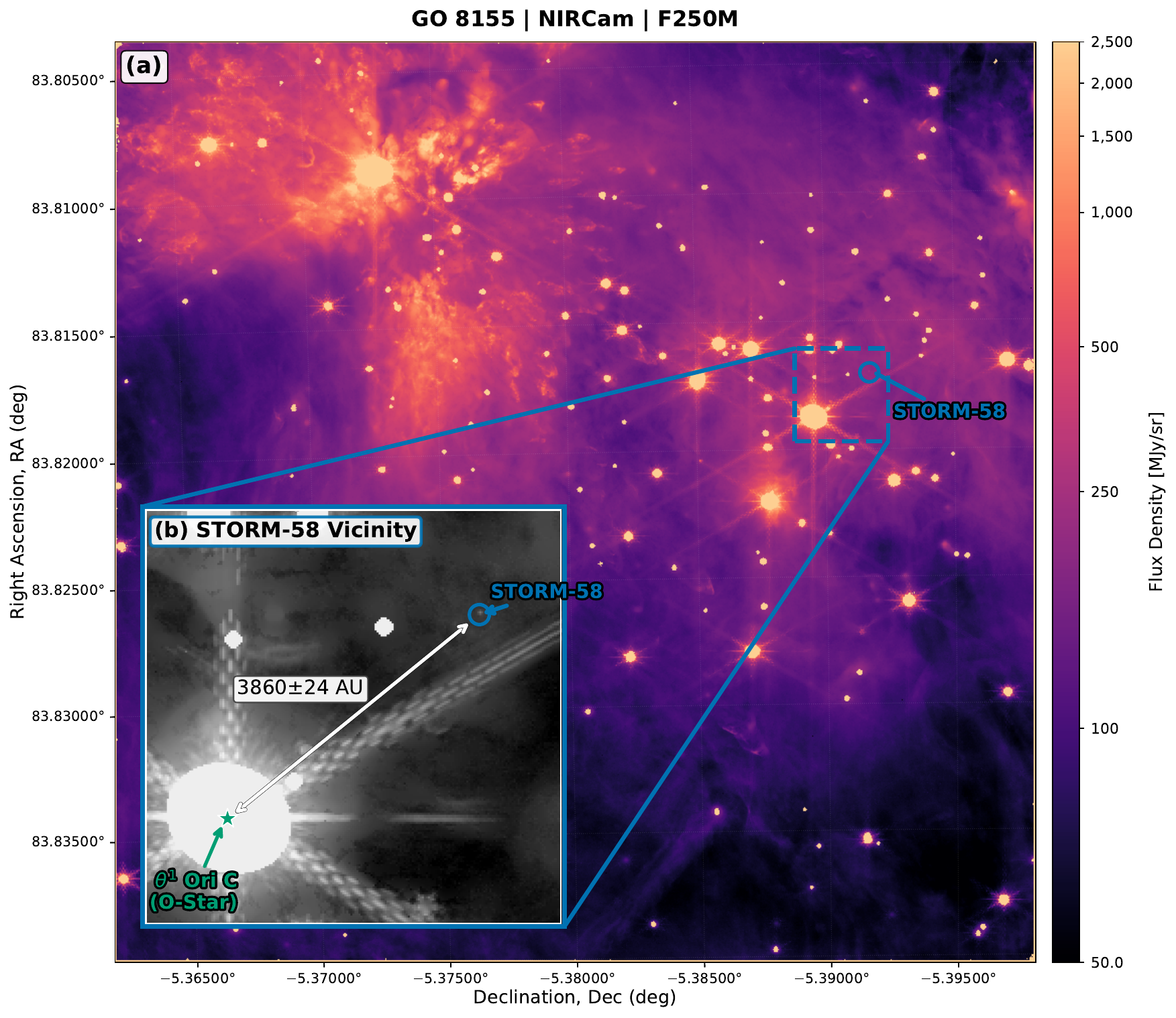}
    \caption{
    \textit{JWST}/NIRCam F250M field of view, including \planetname{}, within the Orion Nebula Cluster.
    Panel~(a) shows the full NIRCam field for F250M, with \planetname{} marked in blue and the region enlarged in panel~(b) outlined by the dashed box.
    Panel~(b) provides a grayscale close-up of \planetname{} and the nearby massive star $\theta$~Ori~C; the arrow marks their projected separation of approximately $3860\pm24$~AU.
    }
    \label{fig:location_storm58}
\end{figure*}

While $\theta^{1}$~Ori\,C's proximity is important as it dominates the XUV flux budget at the location of \planetname{}, there are several stars that are closer to \planetname{},
with the nearest source being a $\sim$0.15 solar-mass star at a projected separation of 1100\,AU.
A view of this local vicinity for \planetname{}, within the wider-field F250M frame is provided in \autoref{fig:location_storm58}. 

\section{Data Reduction and Light Curve Generation}
\label{sec:data_reduction}

We reduce the GO 8155 NIRCam TSO observations of \planetname{} using four independent methods: the \eureka pipeline reduction, the \texttt{OMG} aperture-photometry reduction, a Gaussian PSF-photometry reduction that is a separate part of the \texttt{OMG} pipeline, and a \texttt{stPSF}-based reduction. The \texttt{OMG} pipeline is described in \cite{Limbach2026}, and the aperture photometry based branch of that pipeline produced the light curves reported in other manuscripts within this series. The \texttt{stPSF}-based reduction is described in \cite{Garza2026}. The \eureka pipeline reduction for \planetname{} is described here. We refer to these throughout this work as the \eureka, \texttt{OMG}, \texttt{Gaussian PSF}, and \texttt{stPSF} reductions, respectively.

The purpose of the parallel reductions is to test whether or not the light curve features of interest persist under different but reasonable treatments of source centering, background subtraction, contaminating flux, aperture or PSF definition, outlier rejection, and light curve normalization. Each reduction was developed independently and therefore carries its independent assumptions about how best to extract photometry for a faint source embedded in the ONC's nebular background. Agreement among the reductions is a useful diagnostic as it enables us to determine if any light curve features or artifacts are reduction pipeline dependent.

\begin{figure*}[!]
    \centering
    \includegraphics[width=\textwidth]{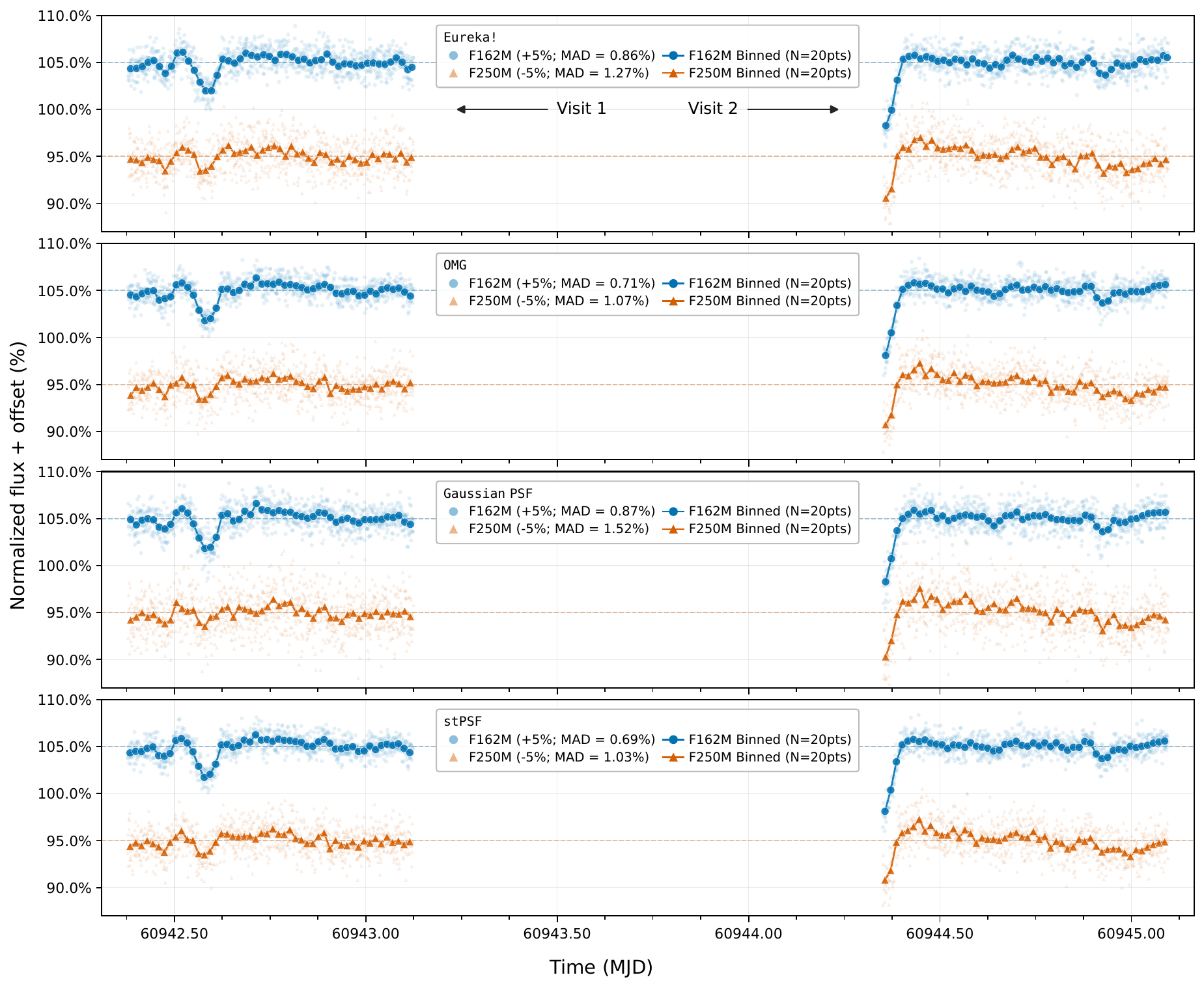}
    \caption{
    Comparison of normalized JWST light curves for \planetname{} in the F162M and F250M filters, with an offset of 10\% between the two bands.
    The four panels show, from top to bottom, the \eureka, \texttt{OMG}, \texttt{Gaussian PSF}, and \texttt{stPSF} reductions.
    Transparent points show the unbinned light curve data, while the larger connected markers show the light curves binned to 20 datapoints per bin.
    All light curves are shown in percent normalized flux as a function of MJD.
    The MAD values listed in each panel quantify the scatter of the corresponding unbinned, normalized light curve. A $\sim$ 29.5 hour gap exists between the two observation epochs, with the visit labels marked in the top panel. \textit{All four datasets are available for download in the online-version of this article.} 
    }
    \label{fig:storm58_lc_compare}
\end{figure*}

A comparison of the resulting light curves for \planetname{} is shown in \autoref{fig:storm58_lc_compare}. The figure displays the F162M and F250M photometric light curves for both GO 8155 visits from all four reductions, with unbinned datapoints shown beneath binned light curves and the corresponding median absolute deviation (MAD) values reported for each extraction, providing insight to the amount of scatter present in each light curve, as a function of band and reduction method. The following subsections describe the four reductions in turn, while later sections use their consistency to inform the interpretation of the transit-like events.

 \begin{figure*}[]
    \centering
    \includegraphics[width=\textwidth]{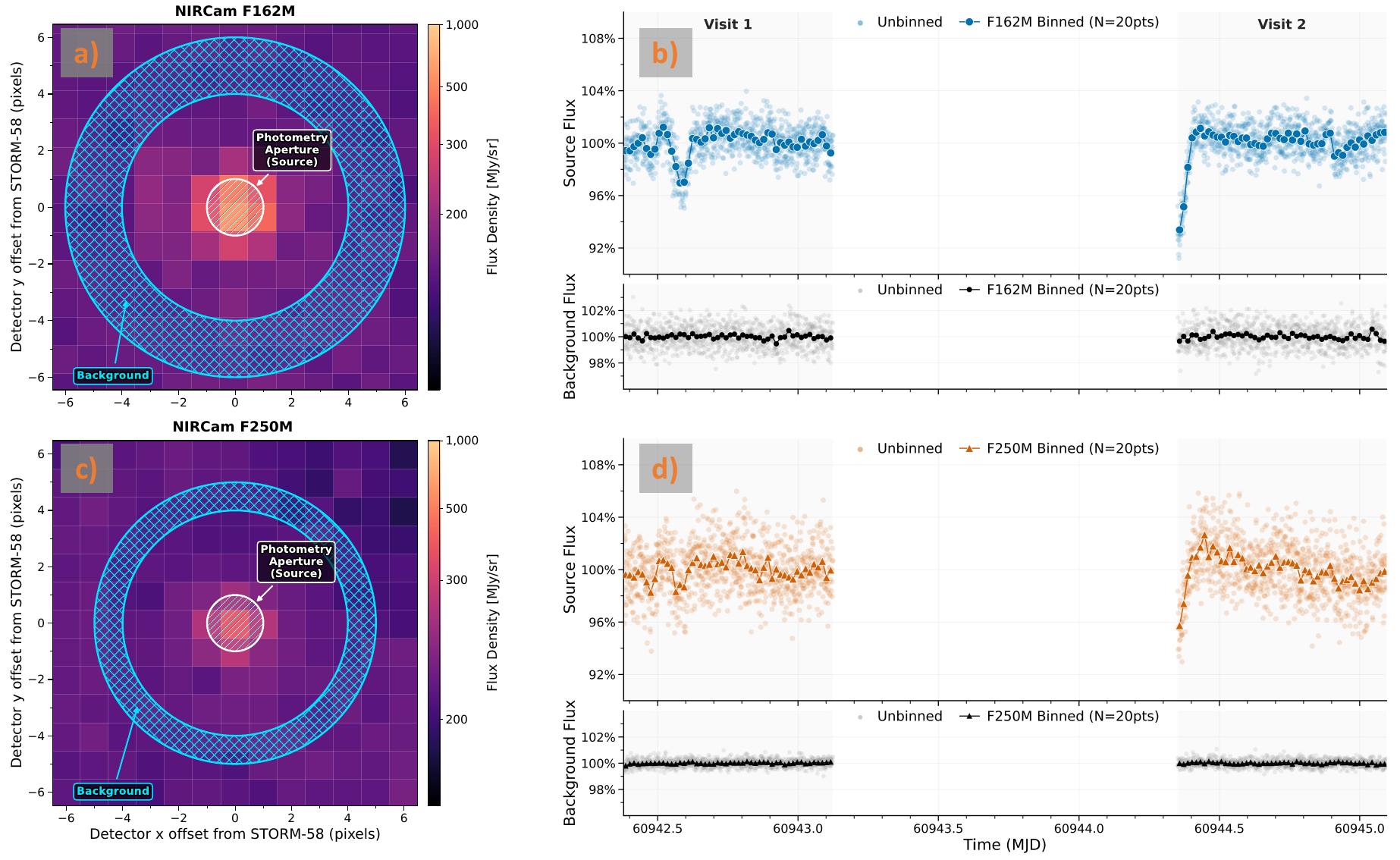}
    \caption{
    Local-background vetting for \planetname{} using the \eureka reduction. Panels~(a) and~(c) show the F162M and F250M detector regions used for light curve extraction. The adopted photometry and background apertures are shown as the white-striped circles and the blue-crossed annulus regions. Panels~(b) and~(d) compare the corresponding normalized source and background time series for the two GO~8155 visits. Unbinned data are shown using smaller transparent markers, while larger markers designate binned data (20 integrations/bin). Source and background light curves are displayed on separate vertical scales. Note that there are several visible dips akin to transit-like features present in the source photometry, but no similarly shaped features occur simultaneously in the background flux. 
    Due to the narrow 1-pixel radius source aperture used for the \eureka photometry, a separate comparison of source aperture sizes is presented in \autoref{fig:storm58_aperture_comparison} to validate the robustness of the event signals relative to possible pointing error. Photometric extractions use a $12\times12$-pixel cut-out. For visual completeness only, one additional row along the bottom and column along the left-edge are shown in panels (a) and (c).
    }
    \label{fig:aperture_background}
\end{figure*}

\subsection{\eureka Reduction}
\label{subsec:data_reduction:eureka} 

One of the four pipelines used to reduce data and generate light curves for this \planetname{} signal discovery is the \texttt{Eureka!} JWST analysis pipeline, version 1.1.2, using CRDS context pmap~v1364 \citep{Bell2022}. For this reduction, we start from the calibrated \texttt{calints.fits} using the data reduction (Stage 3) and light curve generation (Stage 4) \eureka workflows to produce photometric time series data. Following earlier applications of \eureka, we employ the prototype optimization procedure described by \citet{Ashtari2025} to select the extraction parameters that control the aperture definition, local background treatment, light-curve construction, and outlier masking. The optimization procedure is summarized below; complete descriptions of the relevant \eureka stages and parameters are available in the \eureka documentation \footnote{\url{https://eurekadocs.readthedocs.io/en/latest/ecf.html}}.

The F162M and F250M observations are treated separately because the optical paths for the shortwave and longwave NIRCam instruments are separate and have different platescales, so the source is imaged on two different detectors at independent positions in the two filters and therefore requires filter-specific aperture choices. 

For each filter, \eureka ingests a square 12$\times$12-pixel cutout, and performs aperture photometry using \texttt{photutils} with a 1-pixel radius circular source aperture. Pixels intersected by the overlapping aperture boundary (illustrated in \autoref{fig:aperture_background}) are weighted by the amount of their fractional overlap (this also applied to the background annulus). Both the source aperture and background annulus remain fixed from integration-to-integration.  

The background level for each integration is calculated by dividing the flux within the local background annulus by its effective area. The mean background flux per pixel was then multiplied by the effective area of the photometric source, before then being subtracted from the flux of the source aperture.

Outlier rejection is applied in both \eureka's Stage 3 and Stage 4. Stage 3 applies consecutive temporal-rejection sweeps to pixels within the local background; full-frame time-series outlier rejection is disabled to avoid clipping genuine dimming features in the photometry. The use of data-quality flags masking bad pixels does not alter or improve the light curve generated, hence we infer no bad pixels are identified within the photometric apertures processed. Stage 4 then performs a separate, 1-D outlier rejection on the extracted time-series data by sigma-clipping residuals via a moving-mean boxcar filter.

The optimization is performed independently for \eureka Stages 3 and 4, with parameters optimized using Visit 1 applied to Visit 2, providing a consistent reduction for the two observations. Each adjustable parameter in the \eureka control files (ECFs) is varied over a specified grid while the remaining settings are held fixed to default ECF values. For every trial reduction, the optimizer computes a fitness metric from the MAD value of the resulting photometric light curve \citep{Ashtari2025}. The value that yields the lowest MAD is adopted before the optimizer proceeds to the next ECF parameter. This iterative (parameter-by-parameter) search reduces the photometric scatter, improves the background subtraction and optimizes outlier rejection. Descriptions for each of the optimized parameters are provided in \autoref{tab:eureka_params}. The complete optimization histories and selected Stage 3 and 4 parameter values for both filters are shown in \autoref{fig:optimizerHistory}, which demonstrate the convergence of the adopted ECF settings. 

\subsection{\texttt{OMG} Reduction}
\label{subsec:data_reduction:apertureReduction} 

We also compare the data to aperture photometry from the Orion MoonGazer pipeline \citep[hereafter referred to as \texttt{OMG},][]{Limbach2026}. The light curves used here were produced as described by \citet{Limbach2026}. In brief, starting from small cutouts of the JWST image cubes, \texttt{OMG} identifies and treats saturated and telegraphic pixels in the images, performs aperture photometry following \citet{Vanderburg2016ApJS}, and performs a systematics correction similar to that of \citet{Vanderburg2019ApJL}. We note that STORM 58 showed no saturated pixels nor telegraphic pixels near the source, so those steps of the reduction result in no changes to the data on this target. 

\subsection{\texttt{Gaussian PSF} Reduction}
\label{subsec:data_reduction:gaussPSF} 

While extracting aperture photometry, \texttt{OMG} fits each image with a simple 2D Gaussian PSF model. The main goal of this step is to extract diagnostic information (e.g. image centroid positions, changes to PSF shape, etc), but the PSF fits can also be used to produce light curves themselves \citep[see Equation 4 of][]{Limbach2026}. While the photometric precision of the resulting light curves will not be as high as an optimized PSF photometry pipeline that uses a more accurate PSF model that has fewer free parameters describing the shape of the PSF (e.g. see Section \ref{subsec:data_reduction:stPSF}), they can still be useful for assessing the robustness of detected signals.

\subsection{stPSF Reduction}
\label{subsec:data_reduction:stPSF} 

A more accurate but computationally expensive method of building light curves for a point source is to fit synthetic PSFs generated by the \texttt{stPSF} Python package \citep{Perrin_STPSF, PSF2012, PSF2014}. This package takes into account JWST optics, source location on the detector, and the observation epoch to generate an optimized PSF. To generate light curves, we first compute a $20\times20$ PSF grid with offsets from -1 to 1 pixel for each object in a given band and visit. When possible, telegraphic pixels were also identified by eye and removed across both visits (although like in the \texttt{OMG} reduction, none were identified in the vicinity of STORM 58). We then fit a four-parameter flat background + PSF model to each integration using Levenberg-Marquardt least squares fitting \citep{Markwardt2009}. For additional details regarding this reduction, see \citet{Garza2026}.

\section{Background Vetting}
\label{sec:background}

The ONC combines a crowded field of multiple sources within bright nebular emission. Because of this nebulous observing path, an apparent decrease in the flux of \planetname{} could be potentially introduced by temporal variations in the local background, contamination from a neighboring source, or an incomplete representation of the target PSF. We therefore perform two complementary checks at the extraction and image levels. Using the \eureka reduction, we compare the photometric light curve of the source aperture with the simultaneous flux measured in the local background annulus. Using the \texttt{stPSF} reduction, we examine the observed source cutouts, best-fitting PSF models, and model-subtracted residual images independently for both filters and visits.

The aperture and background regions used for this comparison are shown in \autoref{fig:aperture_background}. The background annulus for the \eureka reduction shown in this figure differs between filters, as each filter's independent optimization (see \autoref{fig:optimizerHistory}) yielded different sky annulus dimensions to minimize the scatter in the respective F162M and F250M light curves. For both filters, the local background measurements remain close to their respective visit baselines and do not reproduce the timing, depth, or shape of the features measured in the source aperture. 
In particular, there are many short duration (1-2 hour) dimming events visually apparent in both bands and both visits of the light curves, as well as a much longer variability trend (particularly notable in the F250M data, Visit 2 where the data visually trends downward throughout the visit), that are not present in the background annulus light curve.

\begin{figure*}[t]
    \centering

    \includegraphics[width=0.49\textwidth]
        {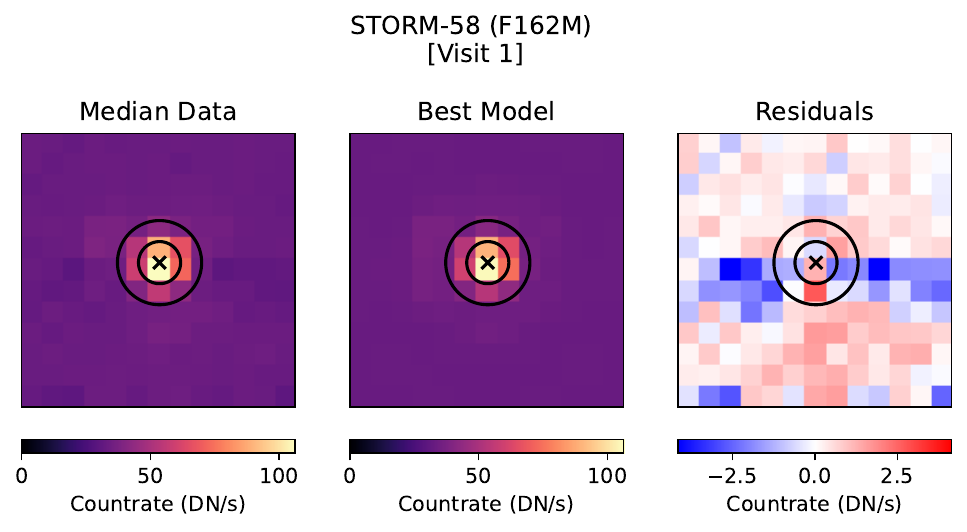}
    \hfill
    \includegraphics[width=0.49\textwidth]
        {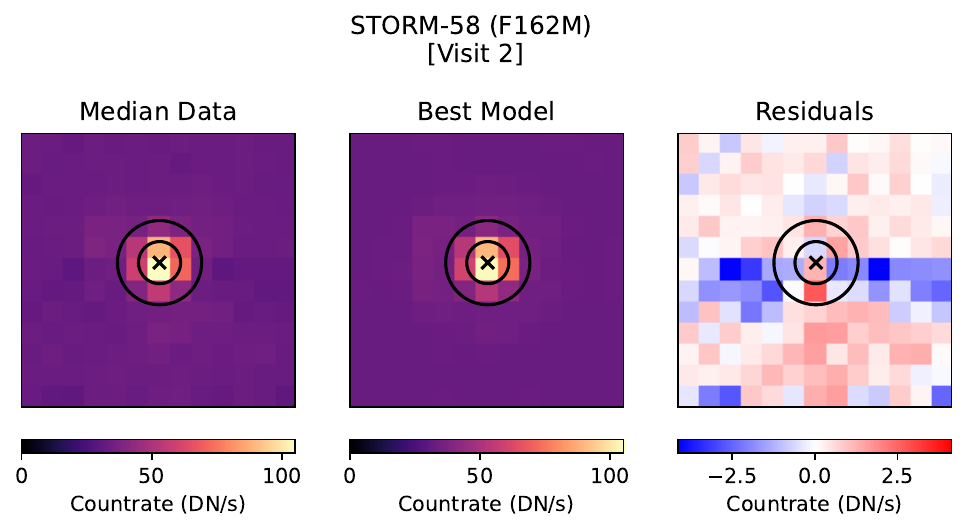}

    \vspace{0.6em}

    \includegraphics[width=0.49\textwidth]
        {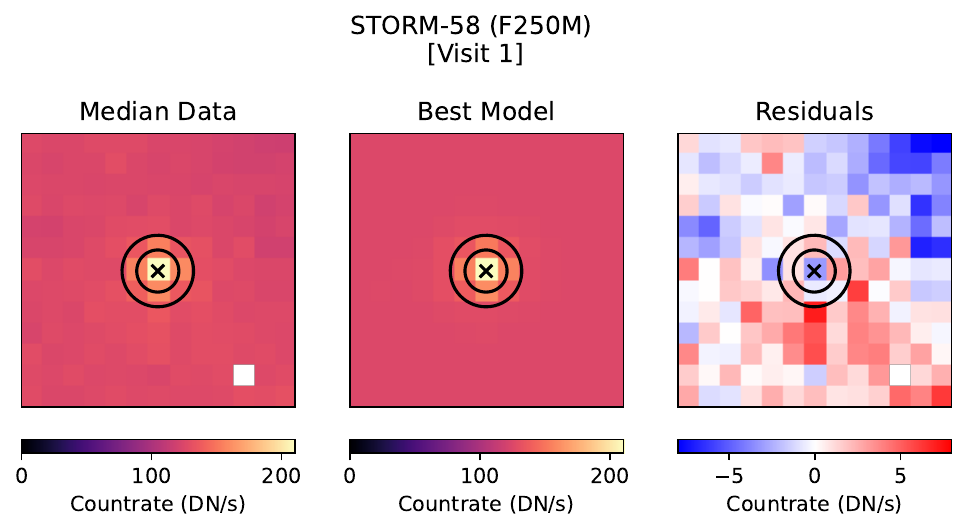}
    \hfill
    \includegraphics[width=0.49\textwidth]
        {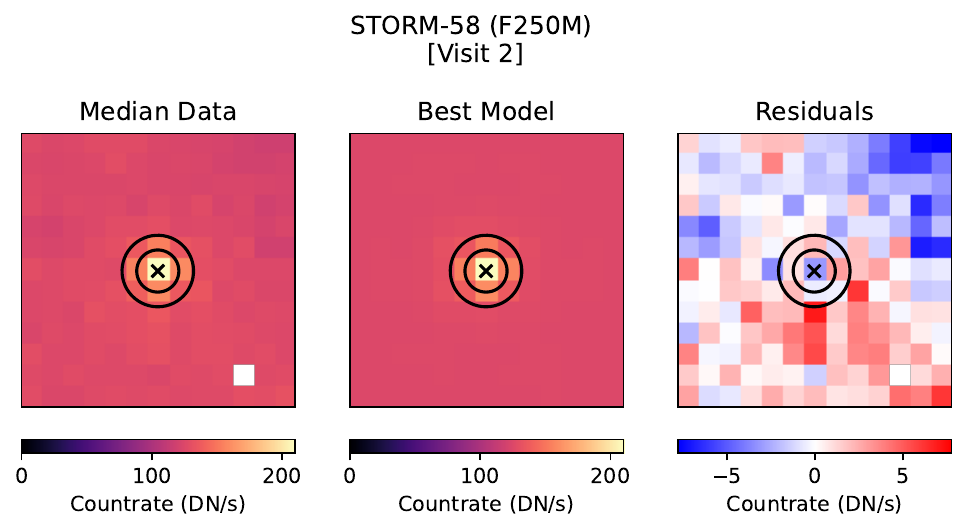}

    \caption{
    Image-domain residual tests from the \texttt{stPSF} reduction of
    \planetname{}.  The top row shows the F162M results for Visit~1
    (left) and Visit~2 (right), while the bottom row shows the
    corresponding F250M results.  Within each image, the left panel
    displays the median of the original source cutout over all integrations, the center panel displays the
    best-fitting \texttt{stPSF} model, and the right panel displays the
    model-subtraction residuals.  The median data and best-fitting
    models share a common intensity scale within each filter, whereas
    the residuals are displayed using a narrower, independently scaled
    diverging color map.  The models recover the shape of the source in both visits and filters, with no obvious comparably
    bright secondary point source remaining in the residual images. Plotted over each plot are a pair of contours derived from injection recovery indicating the minimum separation at which an equal-brightness secondary source would have been detectable and the minimum separation at which a background-limited secondary would have been detectable, respectively.
    }
    \label{fig:stpsf_residuals}
\end{figure*}

To test whether the JWST images of \planetname{} were consistent with a single point source (as opposed to a binary or blended background/foreground sources), we ran the \texttt{stPSF} reduction for each filter and visit, taking the median over all integrations. This reduction returned a best-fit PSF and flat background level. Subtracting this model from the original median data, we obtained the residuals shown in Figure \ref{fig:stpsf_residuals}. In all cases, the remaining residuals showed no evidence for a second source, and the data were consistent with a single point source.

Taken together with the recovery of the candidate features by the four independent light-curve reductions in \autoref{fig:storm58_lc_compare} and additional checks in \cite{Vanderburg2026}, these tests disfavor variations in the local background, the adopted background-subtraction methodology, and an obvious resolved contaminant as explanations for the observed events, and instead point to the observed features in the light curve being astrophysical and originating from \planetname{}.

\section{Host Parameters \& Membership} 
\label{sec:params_membership}

\subsection{Host Parameters} 
\label{subsec:host_params}

We estimate the physical parameters of \planetname{} using the same photometric retrieval and evolutionary model framework that we applied to the broader GO~8155 sample which is described in detail by \citet{Limbach2026}. In brief, the retrievals are used primarily to infer the photospheric bolometric luminosity of the source, its line-of-sight extinction, \ce{H2O} absorption, and possible infrared excess (disk component). The bolometric luminosity is then mapped to mass, effective temperature, and radius using young evolutionary models. Here we repeat that standard analysis for \planetname{}, but with an expanded photometric dataset.

\begin{table*}
    \small
    \caption{Photometry of \planetname{}. The source is named ONC~J083.81688$-$005.39186 in the \cite{2024AJ....168..230L} catalog.}
    \label{tab:storm58Phot}
    \begin{tabular}{lcc|cc|cc}
        \hline
        & \multicolumn{2}{c|}{GTO 1256 -- this work} & \multicolumn{2}{c|}{GTO 1256 -- Luhman 2024} & \multicolumn{2}{c}{GO~8155 -- this work} \\
        Filter & $F_\nu$ ($\mu$Jy) & $m_{\rm Vega}$ & $F_\nu$ ($\mu$Jy) & $m_{\rm Vega}$ & $F_\nu$ ($\mu$Jy) & $m_{\rm Vega}$ \\
        \hline
        F115W & $18.88 \pm 0.66$ & $19.915 \pm 0.038$ & $19.50 \pm 0.72$ & $19.88 \pm 0.04$ & -- & -- \\
        F140M & $22.73 \pm 0.50$ & $19.384 \pm 0.024$ & $24.55 \pm 0.45$ & $19.30 \pm 0.02$ & -- & -- \\
        F162M & $51.42 \pm 1.01$ & $18.247 \pm 0.021$ & $53.69 \pm 0.99$ & $18.20 \pm 0.02$ & $54.58 \pm 1.11$ & $18.183 \pm 0.022$  \\
        F182M & $48.88 \pm 0.90$ & $18.094 \pm 0.020$ & $48.62 \pm 0.90$ & $18.10 \pm 0.02$ & -- & -- \\
        F212N & $69.65 \pm 1.33$ & $17.466 \pm 0.021$ & -- & -- & -- & -- \\
        F250M & -- & -- & -- & -- & $58.61 \pm 2.61$ & $17.338 \pm 0.049$ \\
        F277W & -- & -- & $57.23 \pm 2.64$ & $17.19 \pm 0.05$ & -- & -- \\
        F300M & $46.12 \pm 7.11$ & $17.260 \pm 0.167$ & -- & -- & -- & -- \\
        F360M & -- & -- & $83.85 \pm 3.09$ & $16.23 \pm 0.04$ & -- & -- \\
        F470N & $89.91 \pm 3.06$ & $15.622 \pm 0.037$ & -- & -- & -- & -- \\
        \hline
    \end{tabular}
\end{table*}

The ``standard'' GO~8155 host property analysis used the photometry measured uniformly for the full source sample as described in \cite{Limbach2026}. For \planetname{}, however, the source is of particular interest, and two additional JWST/NIRCam measurements were available in the \citet{2024AJ....168..230L} catalog. We rerun the three standard retrieval branches using an expanded set of 11 photometric points, listed in Table~\ref{tab:storm58Phot}. \planetname{} is an $\sim$18.2\,mag source at F162M ($\sim$H-band), and ranges in flux from 19--90$\,\mu$Jy in the $\lambda=1-5$\,$\mu$m range. Our photometry spans the wavelength range containing $\sim$85\% of the source’s bolometric luminosity. 

\planetname{} is not recovered in the available HST photometry, so the fit uses JWST photometry only. For the GTO~1256 imaging, we adopt our own photometry measurements when available (although the values between the methods are all consistent). We use the \citet{2024AJ....168..230L} values only for the two filters in which we do not report a GTO~1256 flux, F277W and F360M. Because the GO~8155 and GTO~1256 observations are non-simultaneous, we also include both F162M measurements: the GTO~1256 F162M point as well as the GO~8155 F162M photometry. We treat these as separate photometric constraints rather than averaging them, to allow the retrieval to account for the epoch-to-epoch photometric differences. As in the overview paper retrievals, we impose a minimum 5\% uncertainty on each photometric point if the reported measurement uncertainty is smaller, to account for source variability, differences between photometric extraction methods, and other inter-epoch systematics.

\begin{figure*}[]
\centering
\includegraphics[width=1.00\textwidth]{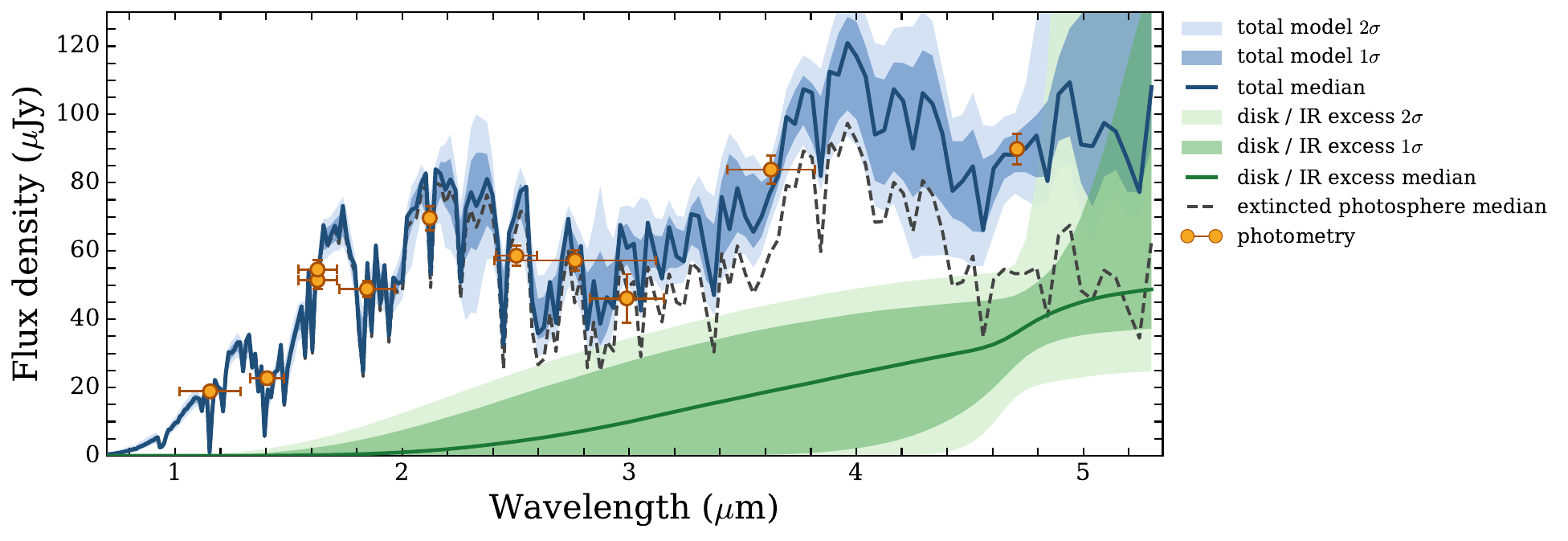}
\caption{Spectral energy distribution of \planetname{} using the expanded JWST photometry set. Orange points show the measured photometry used in the retrieval, including the additional F277W and F360M measurements from \citet{2024AJ....168..230L} and both non-simultaneous F162M measurements. The blue curve and shaded regions show the posterior median, 1$\sigma$, and 2$\sigma$ envelopes for the total model in the disk-inclusive retrieval branch. The dashed dark gray curve shows the median extincted photosphere of \planetname{}, and the green curve with shaded regions show the infrared-excess (disk) component and its posterior uncertainty. The photospheric bolometric luminosity reported in Table~\ref{storm58branches} is computed from the model and excludes the disk/excess component.}
\label{SED}
\end{figure*}

We then reran the same three retrieval branches used for the \citet{Limbach2026} catalog: an extinction-plus-empirical-disk branch, an extinction-only branch, and a no-extinction/no-disk branch. The retrieval results using the expanded set of photometry are summarized in Table~\ref{storm58branches}. The combined values from the three retrieval branches in the final column of the table follow the same convention as in \citet{Limbach2026}: for retrieved quantities, the central value is the median of the branch-level posterior medians and the uncertainty range spans the branch-level 16th--84th percentile intervals. For the evolutionary model quantities, we use the retrieved bolometric luminosity from each branch and we evaluate the corresponding mass, effective temperature, and radius over the 0.5--2~Myr age range. The full SED and retrieval fit are shown in Figure \ref{SED}. We find that the new photometry favors slightly higher masses for \planetname{}: e.g., $8.5^{+5.0}_{-4.6}$\,$M_{\rm J}$ (new retrievals with additional photometry) instead of  $6.8^{+2.8}_{-2.6}$\,$M_{\rm J}$, although they are still within 1$\sigma$ of the values reported in \cite{Limbach2026}.

\begin{figure*}[]
\centering
\includegraphics[width=0.96\textwidth]{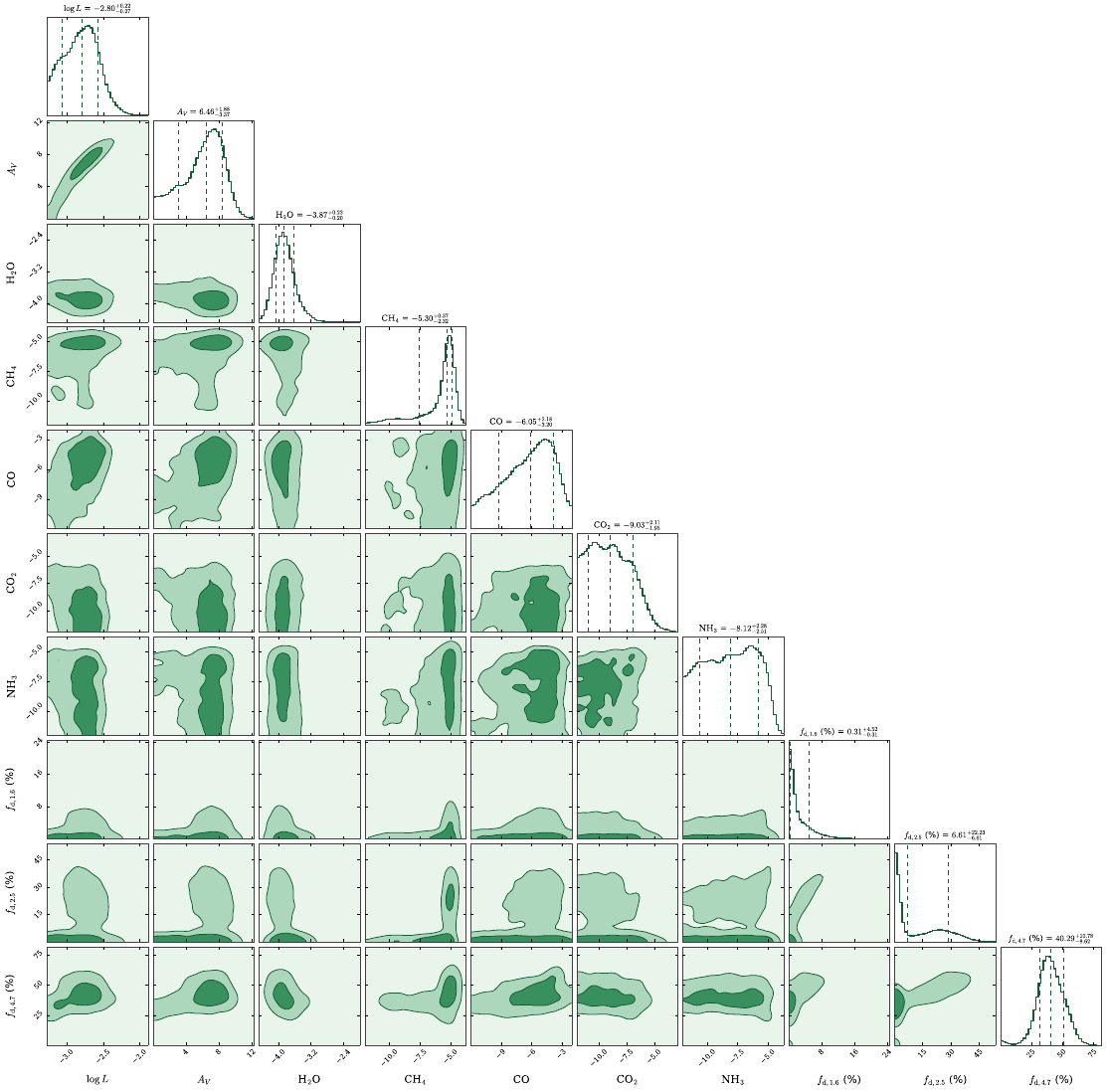}
\caption{Posterior distributions for the disk (IR excess) inclusive \planetname{} retrieval using the expanded set of photometry. The dashed lines are the median and $\pm$1$\sigma$ values for each individual parameter and the shaded regions are the 1$\sigma$ and 2$\sigma$ contours in the 2D parameter spaces. In addition to the standard retrieval parameters, we show derived (from resampling) posterior quantities for the photospheric luminosity and the disk-flux fraction in the F162M, F250M, and F470N bands. The disk fractions are computed by resampling the retrieval posterior and integrating the IR excess component relative to the source's photosphere on the corresponding NIRCam bandpass. Note the lightest green shading is not the 3$\sigma$ contour, but just a style choice.}
\label{HostCorner}
\end{figure*}

For the retrieval branch that includes a disk (IR excess emission), we additionally compute posterior constraints on the IR excess contribution specifically within the GO~8155 imaging bands \citep[which are needed in ][]{Vanderburg2026}. To do this, we resample the posterior in these bands to determine the IR excess contribution. The source's photospheric and disk components are then integrated through the relevant NIRCam bandpasses to compute
$f_{\rm disk}=F_{\rm disk}/(F_{\rm host}+F_{\rm disk})$
in F162M, F250M, and the original disk anchor band, F470N. The same resampled posterior is used to generate the corner plot shown in Figure~\ref{HostCorner}. The quoted medians and 16th--84th percentile intervals in the figure are derived directly from the posterior distribution. Within the disk-inclusive retrieval branch, IR excess is required (4.7$\sigma$) for the \planetname{} system, with substantial excess emission in F470N. Within this IR excess inclusive branch, the F250M disk fraction is a non-negligible contribution with a broad distribution and a modest median value but a high-disk tail, implying that IR excess could contribute non-negligibly in the F250M band.

\begin{deluxetable*}{lcccc}
\tablecaption{\planetname{} host parameters. \label{storm58branches}}
\setlength{\tabcolsep}{4.5pt}
\tablehead{\colhead{Parameter} & \colhead{$A_V$ + disk} & \colhead{$A_V$, no disk} & \colhead{no $A_V$, no disk} & \colhead{Combined}}
\startdata
$\ln Z$ & $-48.73$ & $-50.92$ & $-48.59$ & -- \\
$\log_{10}(L_{\rm bol}/L_\odot)$ & $-2.80^{+0.22}_{-0.27}$ & $-2.97^{+0.41}_{-0.20}$ & $-3.22^{+0.01}_{-0.01}$ & $-2.97^{+0.41}_{-0.26}$ \\
$A_V$ (mag) & $6.5^{+1.9}_{-3.3}$ & $4.2^{+4.5}_{-3.1}$ & $0$ (fixed) & $4.2^{+4.5}_{-4.2}$ \\
$\log_{10}X_{\rm H_2O}$ & $-3.87^{+0.24}_{-0.21}$ & $-3.98^{+0.24}_{-0.20}$ & $-3.95^{+0.31}_{-0.25}$ & $-3.95^{+0.32}_{-0.25}$ \\
$f_{\rm disk,F250M}$ & $0.07^{+0.22}_{-0.07}$ & -- & -- & -- \\
\hline
$M$ ($M_{\rm J}$) & $9.5^{+3.9}_{-2.8}$ & $8.5^{+4.7}_{-3.1}$ & $5.6^{+2.4}_{-1.7}$ & $8.5^{+5.0}_{-4.6}$ \\
$T_{\rm eff}$ (K) & $2318^{+129}_{-209}$ & $2186^{+267}_{-154}$ & $1991^{+54}_{-36}$ & $2186^{+267}_{-231}$ \\
$R$ ($R_{\rm J}$) & $2.41^{+0.38}_{-0.28}$ & $2.22^{+0.60}_{-0.17}$ & $2.01^{+0.08}_{-0.10}$ & $2.22^{+0.60}_{-0.31}$ \\
\enddata
\end{deluxetable*}

The resulting mass estimate for \planetname{} is $8.5^{+5.0}_{-4.6}\,M_{\rm J}$, corresponding to an allowed range of approximately 3.9--13.5~$M_{\rm J}$. Thus, \planetname{} is most likely in the planetary-mass regime (and the host mass constraints is even more strongly constrained by \citealt{Vanderburg2026} when incorporating additional information based on the apparent dilution of the transits). 
The Bayesian evidences of the three standard branches do not show a decisive preference for one model over the others, which we more generally find is typical for this population. The disk-inclusive and no-extinction/no-disk branches have comparable values of $\ln Z$, while the extinction only branch is moderately less favored. We therefore also report the branch combined parameter ranges \citep[analogous to Table 2 in][]{Limbach2026} rather than selecting a single preferred retrieval branch. 

\subsection{Atmospheric Constituents}

Across all three standard branches, the retrievals consistently favor \ce{H2O} absorption, with $\log_{10}X_{\rm H_2O}\simeq -4$. 
To quantify the significance of these molecular opacities, we repeat the disk-inclusive retrieval after removing \ce{H2O} and \ce{CH4}, separately, from the atmospheric model. The no-H$_2$O retrieval produces a substantially poorer fit and does not yield a physically plausible atmospheric solution. The Bayesian evidence for the fiducial model including H$_2$O was $\ln Z$ = -48.73, compared to $\ln Z$ = -73.72 for the previous baseline no-H$_2$O model. By contrast, the no-CH$_4$ retrieval yielded $\ln Z=-48.93$,
corresponding to $\Delta\ln Z=0.20$ and $\mathcal{B}\approx1.2$. We therefore consider this to be strong evidence (model is favored by $\Delta \ln Z$ = 25.0) that H$_2$O opacity is required by the photometric SED model for \planetname{}, whereas the data do not strongly favor the inclusion of \ce{CH4} opacity. 

Because the photometry was obtained at different epochs and \planetname{} can vary by more than 5\% during occultations, we tested whether any single measurement drives the inferred \ce{H2O} abundance by repeating the disk-inclusive retrieval while leaving out one of each of the 11 photometric points at a time. We found that the median water abundance for all cases remained within 0.5\,dex of the full-data result, maintaining strong evidence for the water abundance. We note that the inferred $A_V$ and photospheric luminosity also remained within $1.1\sigma$ of the original values, although our leave-one-out fits generally favored slightly lower values that would reduce the inferred host mass by approximately $1$--$2\,M_{\rm Jup}$. 

We expect H$_2$O absorption to be present in the photospheres of substellar worlds in the ONC, and thus its recovery in the retrieval of the SED is reassuring. Prior studies have even used \ce{H2O}-absorption diagnostics  to identify cluster members and characterize young low-mass stars, brown dwarfs, and planetary-mass candidates \citep[e.g.][]{Allers2013, Allers2007, GennaroRobberto2020} although \ce{H2O} absorption alone does not distinguish young from field ultracool dwarfs \citep{1994MNRAS.267..413J}.

\subsection{Rotation Period} 
\label{subsec:rotation}

\citet{McCarthy2026} investigate the rotation period for \planetname{}. In their analysis, they used the \texttt{RotationTerm} kernel from \texttt{celerite2} to jointly fit the F162M and F250M bands. They used two methods, masking the transits and subtracting a transit model, which produced consistent results. 
They report tentative rotation periods of $19.65^{+1.35}_{-4.99}$\,hr and $20.48^{+1.34}_{-5.09}$\,hr for F162M and F250M, respectively.
They find that the measured variability is consistent with rotation-modulated variability. 
They also find amplitudes of
$1.27^{+0.20}_{-0.26}\%$ in the F162M band
and $2.72^{+0.24}_{-0.21}\%$ in the F250M band. 

The rotation period of \planetname{} is at the short-period end of the rotation periods measured for sources in the GO~8155 sample. This is consistent with the tentative trend toward faster rotation at lower masses found by \citet{McCarthy2026} — note this trend is also expected from theory and based on prior studies of higher mass brown dwarfs and stars in the ONC \citep{2009A&A...502..883R}. Finally, \citet{McCarthy2026} caution that the relatively short observational baseline limits the precision of the inferred rotation periods. However, the source's variability itself is detected at high significance (note that the transit-like events themselves were masked during the variability analysis).

\subsection{\planetname{} Cluster Membership}

The $\sim$20\,yr Keck/NIRC2 and JWST/NIRCam astrometry presented by \cite{Kyle} shows that \planetname{} has a small proper motion comparable to other sources in the ONC and is inconsistent with the much larger proper motions that are expected for a foreground field M-dwarf or brown dwarf. Independently, the low extinction inferred from \planetname{}’s SED does not allow high extinctions (e.g., \planetname{} is $A_V<11.9$\,mag with 99.9\% confidence), and is therefore inconsistent with being a background source viewed through the full dust column behind the Trapezium \citep[which is $A_V\approx30$;][]{2011A&A...533A..38S}. The extremely high source density of the Trapezium core further makes a chance foreground alignment unlikely \citep{Limbach2026}, while \planetname{}’s  rotation period and IR excess emission at $4.7\,\mu{\rm m}$ are also consistent with youth and other substellar objects in the ONC. Additionally, the allowed extinction-luminosity covariance excludes \planetname{} being a substantially more luminous/massive ONC object hidden by additional dust. Together, these multiple lines of evidence towards membership (with a lack of any metrics that are inconsistent with it being an ONC member) establish \planetname{} as a very likely low-mass member of the ONC.

\section{Identification of Transits} 
\label{sec:lc_analysis}

\begin{figure*}
    \centering
    \includegraphics[width=\textwidth]{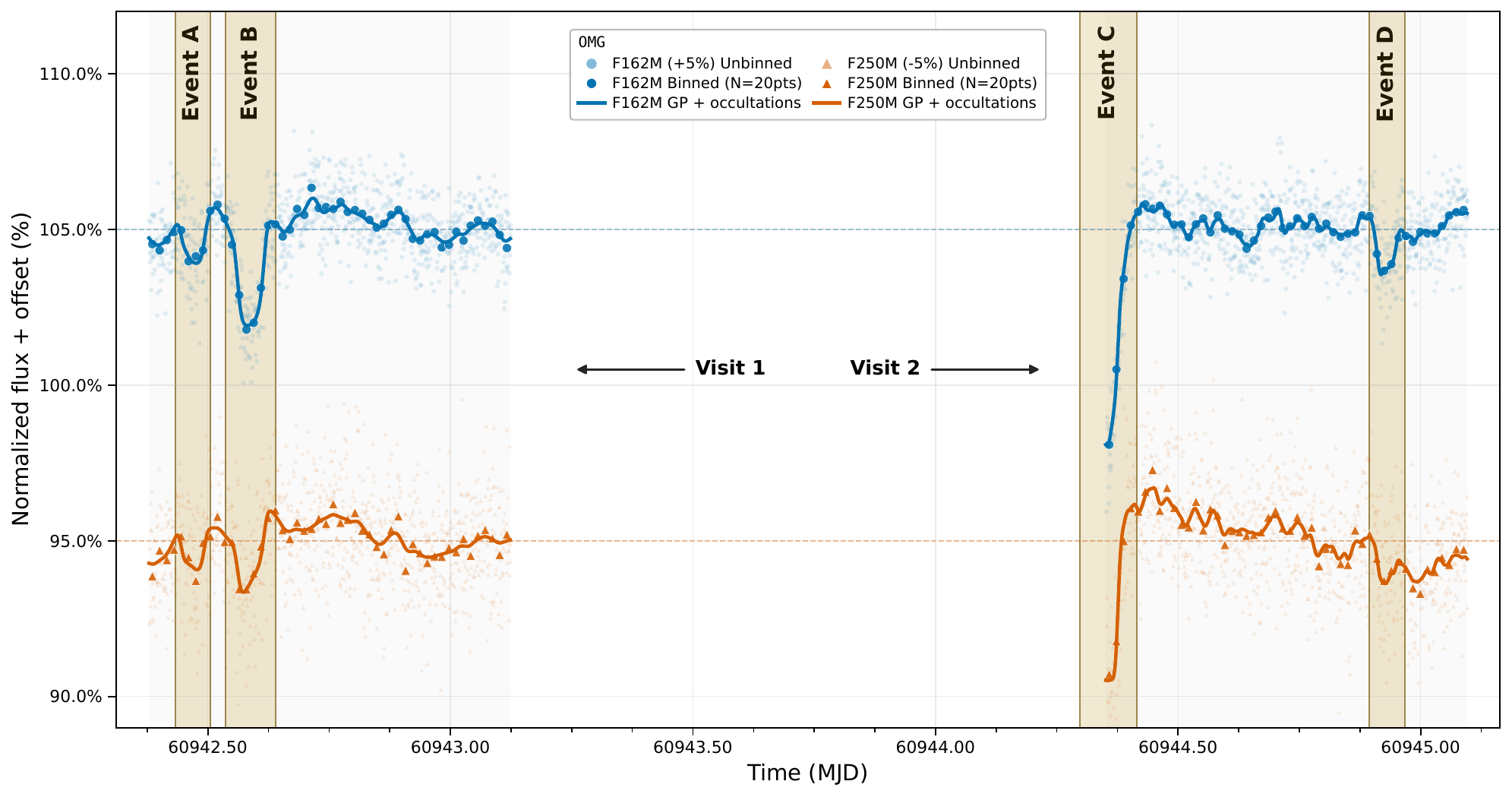}
    \caption{
    Four transit-like events identified in the \texttt{OMG} light curves of \planetname{}. F162M photometry is shown in blue, while F250M photometry is shown in orange. Transparent markers points show unbinned data, while darker connected markers show binned measurements (20 integrations/bin). Solid curves show the adopted Gaussian-process using four-transit models. Transit depths are held fixed to values from \autoref{fig:reduction-comparison-corner-plots}. Transparent golden-colored intervals identify the windows for the four events. Events~A and~B occur during Visit~1, Event~C is partially observed at the beginning of Visit~2, and Event~D occurs near the end of Visit~2.
    \label{fig:labeled_events}
    }
\end{figure*}

\subsection{Visual Inspection of Light Curves} 
STORM 58 first came to our attention during a visual inspection of the preliminary \texttt{Eureka!} light curves produced for the GO 8155 targets. Multiple members of the collaboration visually inspected all light curves by eye in each band and visit. Visual searches for transits often identify signals that may be missed by automated searches \citep[e.g.][]{2016ApJ...822....2U, 2017AJ....153..180S, 2022PASP..134g4401K} and are especially helpful for the sample of young variable objects observed in this program. \planetname{} stood out as having atypical morphology and was independently flagged by all team members inspecting the light curves. Its light curve contained multiple short duration dips with transit-like morphologies, including four events readily visible by eye. We therefore flagged \planetname{} as a compelling, high priority transit candidate prior to a formal statistical search. The significance of these transit-like events is quantified and assessed relative to the broader population of light curves with the automated search techniques presented below.

We specifically identify 4 candidate events in the \planetname{} light curve by visual inspection, which we label Events~A--D in \autoref{fig:labeled_events}. Events~B and C are the two most obvious features in the light curve and were immediately apparent in the earliest version of the preliminary \texttt{Eureka!} light curves, prior to the later improvements and higher-precision reduction in that pipeline as well as additional high-precision reductions. Both are clearly visible in F162M and are also apparent in F250M (note that the F250M light curve has both more Poisson noise and more red noise). Event~B is visibly shallower in F250M than in F162M, whereas this difference is less apparent by eye for the partial Event~C. In this case, the host's rotational variability has a larger amplitude in F250M and trends downward throughout Visit~2, making the relative depth of the partial event more difficult to judge by eye. However, a quantitative analysis conducted in a companion paper \citep{Vanderburg2026} measures a shallower depth in F250, and attempts with fits that keep the depths of the C event similar in both bands leave a strong over-subtraction residual in F250M. 

As additional higher-precision reductions of the GO~8155 light curves were produced, two lower-amplitude features, Events~A and D, were also independently identified by multiple members of the collaboration. Both are clearly visible in F162M. Event~A is also visually identifiable in F250M, while Event~D is substantially less apparent in F250M, where the light curve seems to contain more red noise near the event. Generally, the candidate events are less prominent in F250M for three reasons: (1) greater point-to-point scatter, (2) more red noise (correlated variability), and (3) the candidate features themselves are genuinely shallower at longer wavelengths \citep[see][]{Vanderburg2026}. 

In addition to multiple members of our team identifying these events independently by eye, we also noted that the events appear symmetric and have short durations of order a few hours, giving them morphologies that are visually consistent with transit-like events expected for this population. \autoref{fig:labeled_events} shows the F162M and F250M \texttt{OMG} light curves with Events~A--D labeled for reference.

The \planetname{} light curve was unusual compared with the other transit-like candidates identified by visual inspection in GO~8155. Other objects with transit-like events (e.g., the dippers in our sample) generally show large-amplitude variability on timescales comparable to a substantial fraction of a visit, with the amplitudes of the transit-like features similar to or, more often, smaller than those of the shorter-duration candidate events themselves. In contrast, the four short-duration features in \planetname{} stand out clearly above the lower-amplitude underlying variability, particularly in F162M, and the fully observed events show comparatively symmetric transit-like morphologies.

\subsection{Blind Recovery of Transits} 
\label{subsec:lc_fitting}

After we identified the apparent transit-like events of STORM 58 in our visual inspection, we conduct an automated blind search for transits within the full GO~8155 dataset following the methods described by \citet{2024AJ....168...54L}, \citet{2025ApJ...992L..16H}, and \citet{2025AJ....170..357W}. 
Identifying the transits in an automated search and placing them in the context of all possible transits in the full dataset could lend additional credence to the signals. 

\subsubsection{Methodology}

In brief, our strategy is to fit each light curve with two models: one with only a Gaussian Process (GP) model, and one with a GP and a transit. We estimate the marginalized likelihood of each model fit using nested sampling, and identify real transit signals based on the likelihood ratio. 
We start by preprocessing the light curves. We use the \texttt{OMG} light curves for this analysis. Each light curve is normalized by its mean flux and divided into 200 equal-duration time bins, corresponding to a typical sampling interval of 5 minutes. For each bin, we adopt the mean time and mean normalized flux of the measurements within that bin. The point-to-point scatter of the unbinned light curve is calculated following \citet{Limbach2026}. 

We then fit each light curve in the sample with two models: a Gaussian Process (GP)+Transit and GP-only model. The GP model is non-parametric with a quasi-periodic kernel that returns a Gaussian distribution of functions to represent the shape of the variability in a light curve \citep[the GP model is the same as used in ][and is described in more detail there]{2024AJ....168...54L,2025AJ....170..357W,2025ApJ...992L..16H}. In the GP-only case, any variation in flux over time can be fully attributed to intrinsic changes in the host. The GP+Transit model assumes that there is an additional decrease in flux that can be described as distinct from the host variability. We fit this transit using a four-parameter trapezoidal model. Due to computational limitations, we conducted the full transit search with a transit model that does not include limb darkening. However, a full treatment of limb darkening is given for the fits in \cite{Vanderburg2026}. The free parameters of the transit model are transit mid-time $t_0$, depth $d$, duration, and slope (the fractional ingress/egress duration). We list the transit priors listed in Table~\ref{Tsearchpriors} for our GP+transit search. We calculate posterior distributions and Bayesian evidence using nested sampling with \texttt{dynesty} \citep{Speagle2020MNRAS}. The GP-only and GP+transit models contained six and ten free parameters, respectively. For each fit, we used 400 live points and an initial log Bayesian evidence ($\ln Z$) stopping tolerance of 1.0.

We fit each source, band, and visit separately to determine whether the Bayesian evidence of each light curve favors the best fit model with or without a transit. Specifically, the F162M and F250M light curves were not fit together, and no fit parameters were shared between the two visits. Therefore, a source observed in both filters produced four independent light curves in the search.

We note that we manually excluded 14 light curves from our search based on our visual inspection, which identified them as possibly flaring candidates. We found that these objects are better fit by flare models described in \citet{Ju2026}. Because we do not include a flare model in the model comparison used to identify transits, the flares tended to produce false search results. 
In total, we analyzed 572 total light curves (counting each band, visit, and source separately). 

The result of these fits is that for each light curve, we measure the (natural) log evidence ratio (log Bayes factor) $\Delta\ln Z$ between the pure variability (GP) model and the model including a transit. To identify transits, we must set a threshold for detections. We use the Jeffreys' scale \citep{Jeffreys1998} for interpretation of the Bayesian evidence, where $\Delta\ln Z = 0-1.2$ is no model preference, $\Delta\ln Z>1.2$ is substantial evidence, $\Delta\ln Z>2.3$ is strong evidence and $\Delta\ln Z>4.6$ is decisive. 

\subsubsection{Results}

\begin{figure}
\includegraphics[width=\columnwidth]{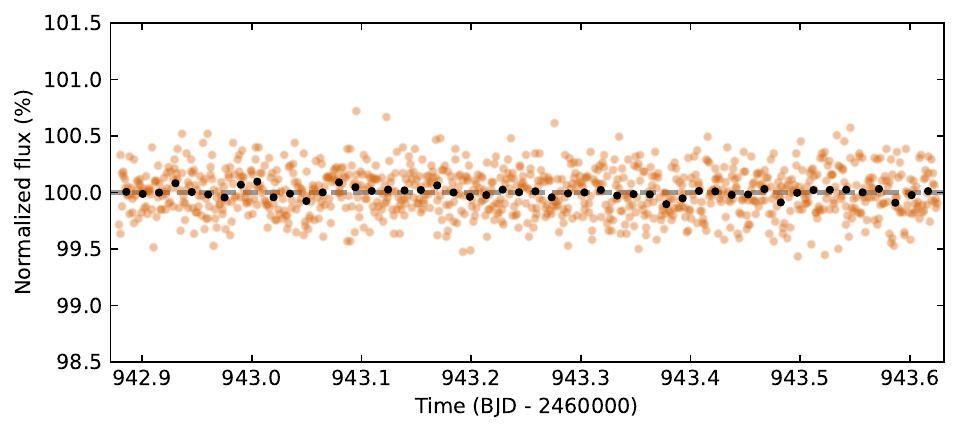}
\caption{STORM~116 is an example of a light curve that displays an extremely high-precision flat-line morphology that strongly disfavors the GP+transit model at a $\Delta\ln Z = -17.7$.}
\label{ThisIsAFlatLine}
\end{figure}

\begin{figure}
\includegraphics[width=\columnwidth]{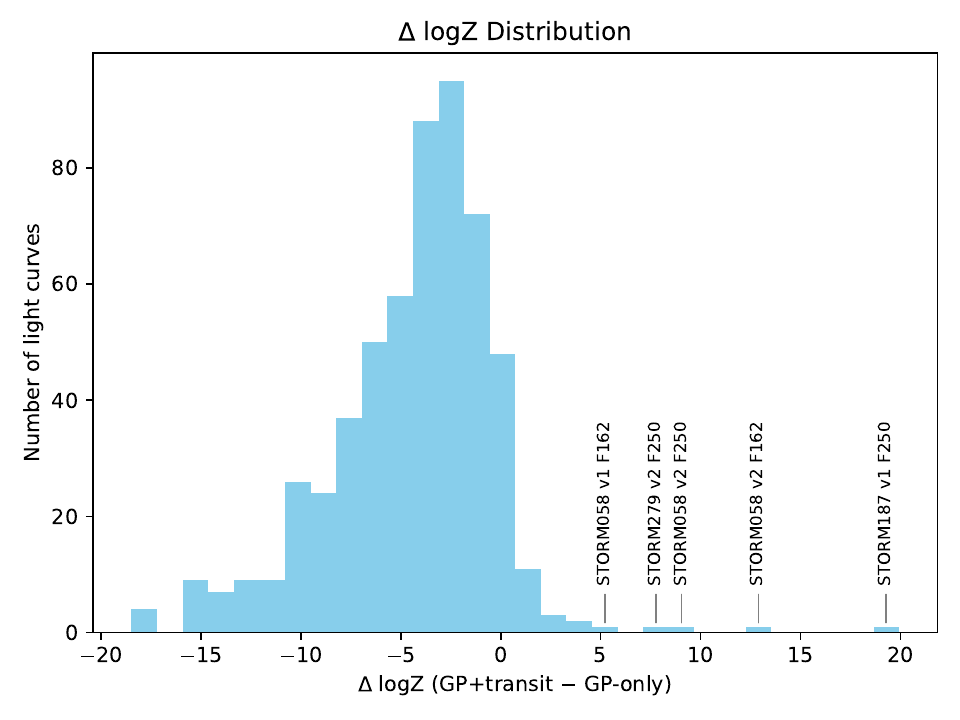}
\caption{$\Delta\ln Z \equiv \ln Z_{\rm GP+transit}-\ln Z_{\rm GP-only}$ distribution from the full GO 8155 light curve sample blind search for transit-like events. Positive values favor the transit model. There are five labeled events with $\Delta\ln Z>4.6$, of which three are in \planetname{} and two are in two different dipper light curves.}
\label{hist}
\end{figure}

Figure \ref{hist} shows the distribution of $\Delta\ln Z$ values resulting from our transit search across all GO~8155 light curves. The shape of this distribution appears similar to a skew normal distribution, evident by the extended negative tail of the distribution where the GP-only model is preferred and the sharp fall-off in the distribution towards positive $\Delta\ln Z$ values where only a few outliers show a strong statistical preference for the GP+transit model. The extended negative tail is expected because the minimum allowed transit depth is $0.2\%$, forcing the GP+Transit model to include a transit even when no transit-like event is present. For extremely high-precision, flat light curves, this required $\geq0.2\%$ transit is strongly disfavored, producing very negative $\Delta\ln Z$ values (see Figure \ref{ThisIsAFlatLine}).

Within the full GO~8155 search of over 500 light curves (containing $\sim250$ host objects with two visits each), there are only 5 light curves that prefer the GP+transit model with decisive evidence $\Delta \ln Z >4.6$ (labeled on Figure \ref{hist}). Of these five light curves, three correspond to \planetname{}. The remaining two are STORM~279 and STORM~187, both of which are independently classified as dippers. Because some dippers can be characterized by transiting circumplanetary material, the identification of transit-like events in these light curves is not unexpected. These sources are discussed further in \citet{Garza2026}. The objects classified as dippers in our sample tend to have much higher variability amplitude over long ($\sim$10s of hours) timescales as well as jumps in the lightcurve and steep increases or decreases in flux, but lack symmetry. However, \planetname{} is distinct from these in that this source does not have the large peak-to-valley amplitude characteristic of a dipper; it is the only source flagged multiple times by our code, with events that have similar morphologies \cite[see][]{Vanderburg2026}. 

As an additional control test, we repeat the blind search on the flipped light curves. The independently classified dippers remained strongly detected among the positive $\Delta\ln Z$ outliers. In particular, STORM~187 (which produced the largest $\Delta\ln Z$ in the original search and is independently classified as a dipper) also produced the largest $\Delta\ln Z$ in our flipped light curve search. This behavior demonstrates that the complex dipper variability can produce strong preferences for the GP+transit model in either orientation, and helps to explain why dippers appear among the strongest detections in the survey wide search. However, in contrast to the dippers, none of the flipped \planetname{} light curves produced a significant detection. The absence of corresponding detections after flipping the light curves gives an additional check that the \planetname{} results are associated specifically with downward, transit-like features rather than the generic structured, high frequency variability characteristic of dippers that is flagged in both flipped and unflipped light curve orientations. This test further distinguishes the \planetname{} signals from the dipper detections in the full sample.

\begin{figure}[]
\centering
\includegraphics[width=0.47\textwidth]{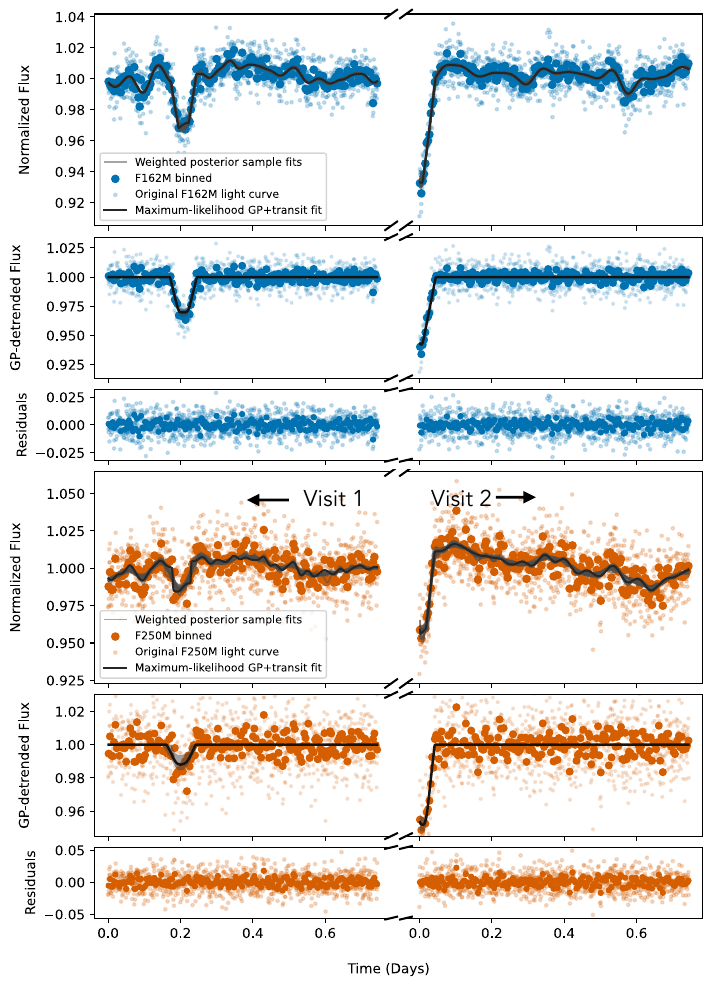}
\caption{F162M (blue) and F250M (red-orange) light curves of \planetname{} showing the GP+transit fit (top panels in each band), the GP-detrended transit-like events (middle panels) and the residuals (bottom panels) and the detection of events B and C. Note that because we only model one transit per visit, the shallower dips (A and D) are absorbed by the highly flexible GP model.}
\label{mainlc}
\end{figure}

The results from the GO~8155 search specifically for \planetname{} are shown in Figure \ref{mainlc}. The code detects matching events with mid-times consistent within 10 min in both bands and both visits. 

To illustrate that the detection of these two events is consistent regardless of reduction method, we repeat the search in the light curves using two other light curve reductions (\texttt{Eureka!} and \texttt{stPSF}) in addition to \texttt{OMG}. We find that the events are detected in all reductions with similar event morphologies, as illustrated in Figure \ref{fig:reduction-comparison-corner-plots}. We conclude that the detection of these signals does not depend strongly on the reduction methodology. We therefore continue with the \texttt{OMG} light curves for the remainder of our analysis.

\begin{deluxetable}{ll}
\tablecaption{Priors Adopted in the Blind Transit Search
\label{Tsearchpriors}}
\tablehead{
\colhead{Parameter} & \colhead{Prior}
}
\startdata
Transit Mid-time, $t_0$ & $\mathcal{U}(0,\,T_{\rm span})$ \\
Transit Depth, $d$ & $\mathcal{U}(0.002,\,0.060)$ \\
Transit Duration & $\mathcal{U}(45~{\rm min},\,4~{\rm hr})$ \\
Transit Slope & $\mathcal{U}(10^{-4},\,1)$ \\
\enddata
\tablecomments{$T_{\rm span}$ is the duration of the individual light curve.}
\end{deluxetable}

\section{Statistical Significance of Transit Signals}\label{sec:stats}

After identifying the transit signals, we assess the statistical significance of the signals. We use multiple methods including matched filter analysis, which has been used extensively to detect and quantify significance of signals in the Kepler and TESS missions, as well as newer methods like computation of the Bayes factor between models with and without transits using nested sampling. Table~\ref{Eventsignficances} summarizes the significance of all the events identified in the \planetname{} light curves. It lists the matched filter detection significance as well as the log likelihood ratios from the Bayesian model comparison and the agreement in event mid-times between the two bands from the nested sampling analysis.  

\subsection{Matched Filter detection significance}

We first measure the statistical significance of the STORM 58 transits using a matched filter analysis, similar to methods that have traditionally been used to detect transit signals in both Kepler and TESS light curves \citep{2002ApJ...564..495J,2023ApJ...944L..35G}.

For this analysis, we complete the following steps for each of the four candidate transit events (A/B/C/D): 
\begin{enumerate}
    \item Starting from the \texttt{OMG} light curve of STORM 58, we first subtract off a best-fit model of all transit features besides the one under consideration. We did this for the light curves from both the F162M and F250M bands. 
    \item We fit a basis spline to each band light curve (with all other signals removed) with break points spaced every 0.5 days and iterative outlier removal to model the longer timescale variability \citep[see, e.g.][]{Vanderburg2014PASP}. We subtract the best-fit spline from the light curves. 
    \item  Next, we construct a template of the transit for the candidate event and shift the mid-time of the transit across each light curve, evaluating the template at times corresponding to each unbinned timestamp (every $\approx$64 seconds) from the beginning to the end of the observation. We subtract 1 from each transit model to put the out-of-transit flux at 0. At each of the trial mid-times we evaluate how well the transit template matches the F162M and F250M light curves by multiplying the subtracted transit model by the spline-subtracted light curve and summing the product. We repeat this calculation over the full light curve to produce the matched filter response as a function of our trial mid-times in each band.
    \item We also computed an overall response by adding the responses for the F250M and F162M light curves together, weighted by the inverse scatter in the responses (away from the location of the transits). 
    \item We then measured the signal-to-noise ratio of the transit events by dividing the amplitude of each response at the actual time of transit by the standard deviation of the response curve (away from transits). We report the signal-to-noise ratios from the F162 response alone because they were slightly higher than than in the combined response (suggesting some non-Gaussian noise properties).
\end{enumerate}
 
 This procedure provides a robust measure of the S/N because the noise distribution is measured directly from the light curve and incorporates the effects of time correlated (red) noise rather than assuming purely white Gaussian noise. We found that the deepest events are both highly significant. Dip C is detected at $23.8\sigma$ and dip B is detected at approximately $10\sigma$. The two shallower events A and D are detected at $4.1\sigma$ and $4.7\sigma$, respectively.

\subsection{Bayesian Model Comparison for the two strongest events (B and C)}
\label{subsec:detection_significance}

We also estimate the detection significance for each of the possible transits in the \planetname{} light curve using the machinery of our blind transit detection pipeline (described in Section \ref{subsec:lc_fitting}) to perform Bayesian model comparison. Instead of returning a frequentist significance in terms of Gaussian standard deviations $\sigma$, this analysis returns (natural) log likelihood ratios $\Delta \ln Z$. Because our transit search code is built to only detect a single transit at a time, we perform the analysis on individual dips. To analyze the weaker signals in the light curves, we subtract best-fit models of the stronger signals as a preprocessing step (discussed in Section \ref{weakermodelcomparison}). In the following subsections, we discuss the significance of each dip in detail.

\begin{figure*}[p]
    \centering

    \begin{minipage}{0.49\textwidth}
        \centering
        \includegraphics[width=\linewidth]
        {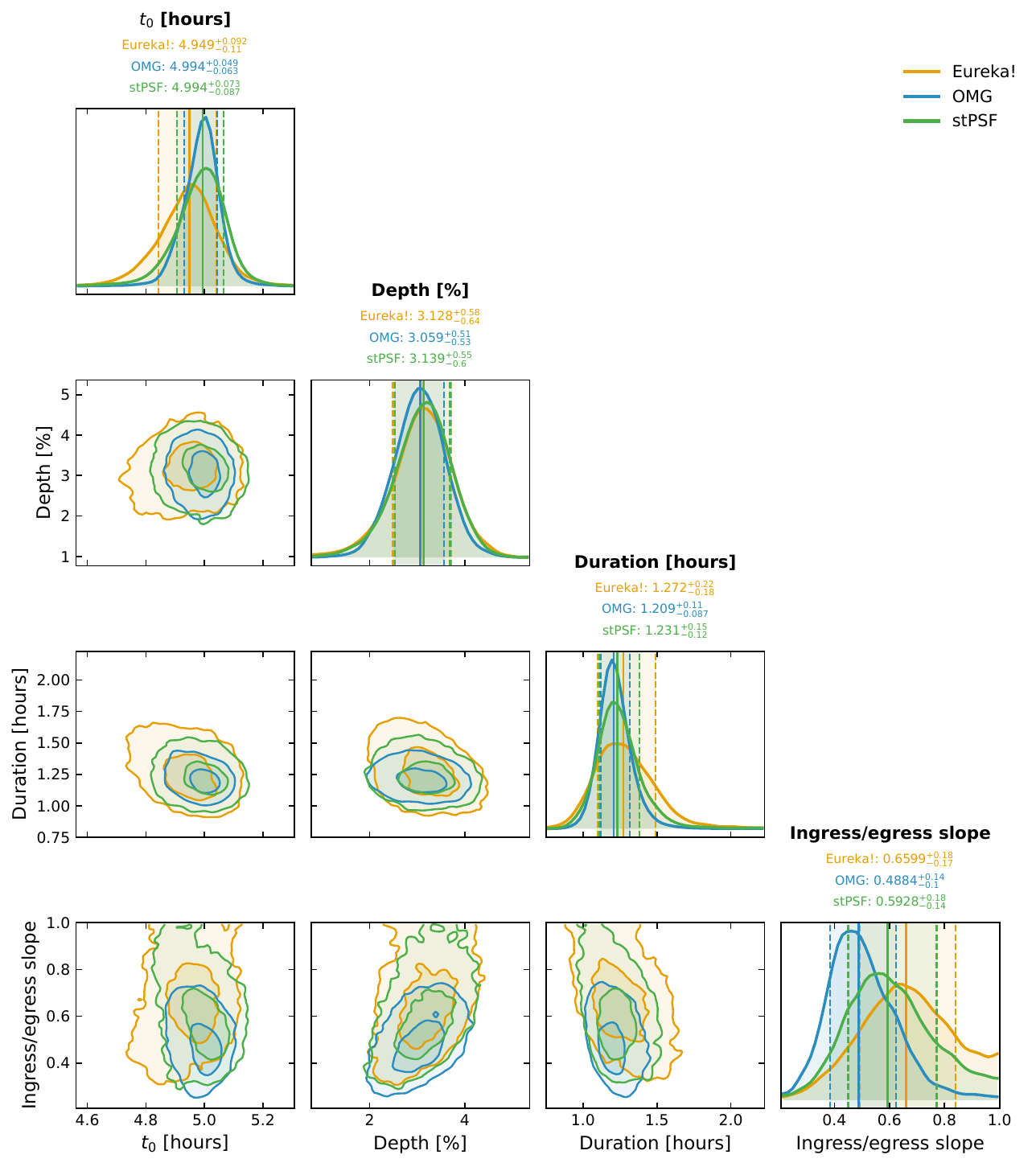}
        \par\smallskip
        \textbf{(a)} Visit 1, F162M
    \end{minipage}
    \hfill
    \begin{minipage}{0.49\textwidth}
        \centering
        \includegraphics[width=\linewidth]
        {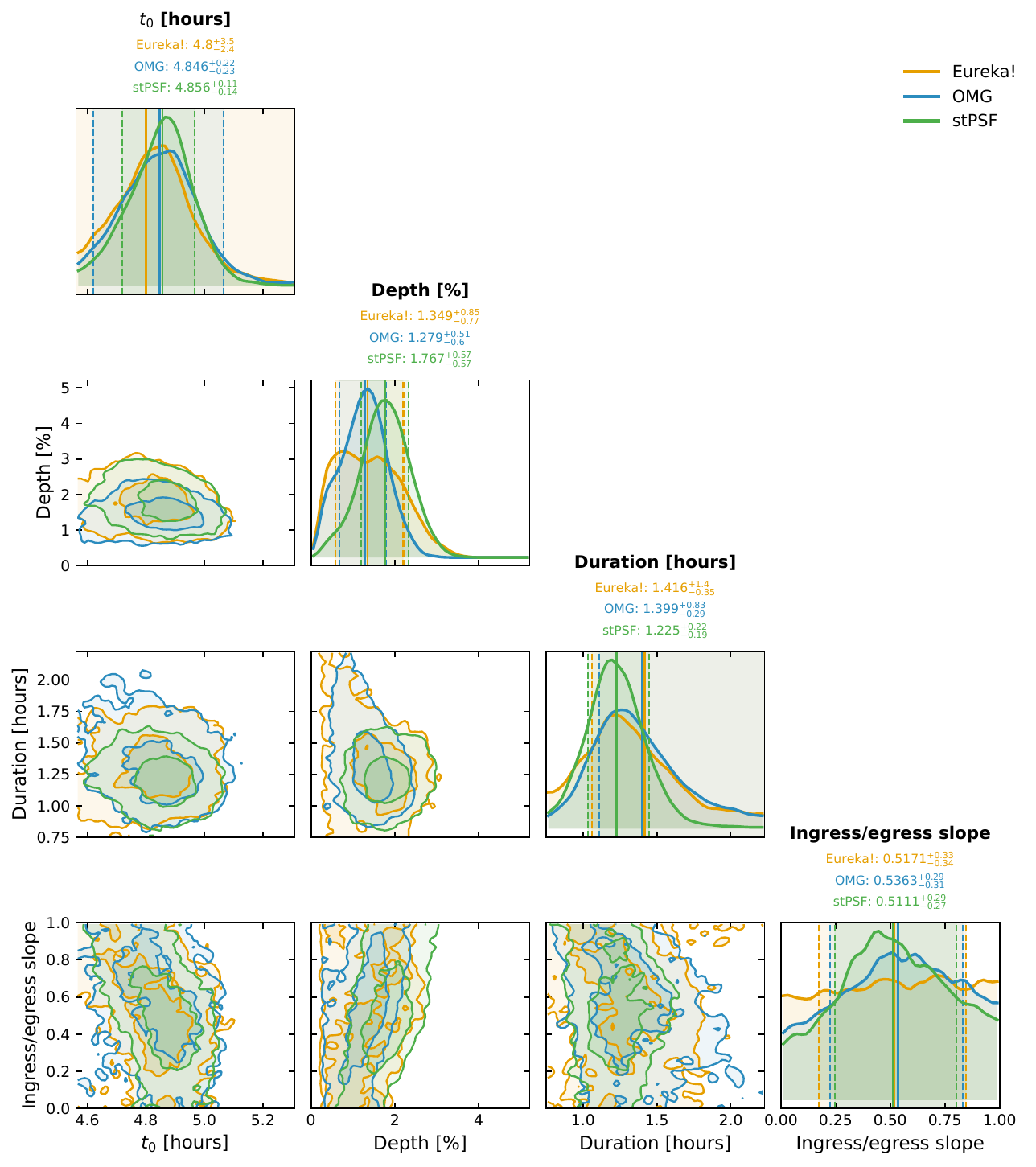}
        \par\smallskip
        \textbf{(b)} Visit 1, F250M
    \end{minipage}

    \vspace{0.5cm}

    \begin{minipage}{0.49\textwidth}
        \centering
        \includegraphics[width=\linewidth]
        {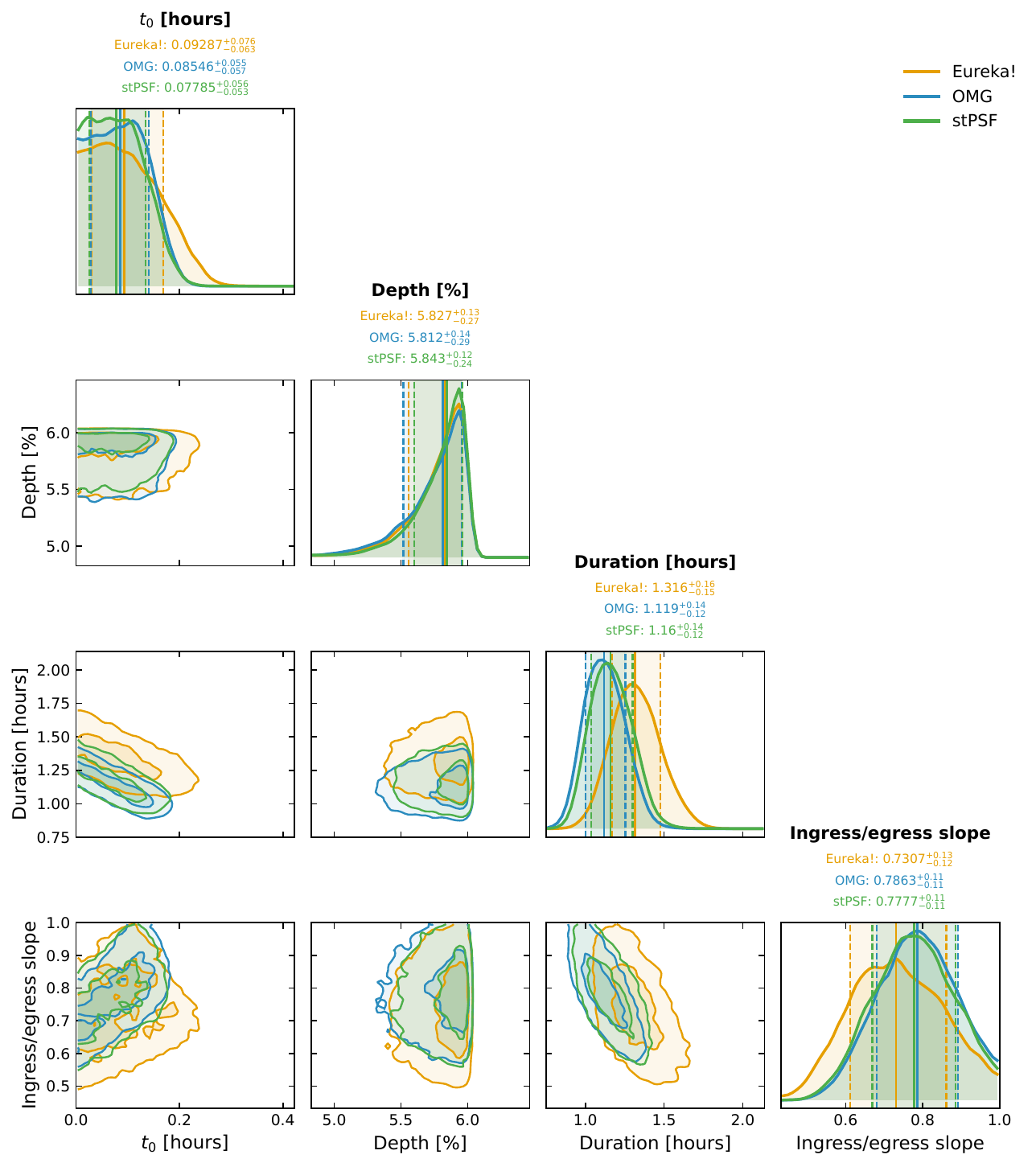}
        \par\smallskip
        \textbf{(c)} Visit 2, F162M
    \end{minipage}
    \hfill
    \begin{minipage}{0.49\textwidth}
        \centering
        \includegraphics[width=\linewidth]
        {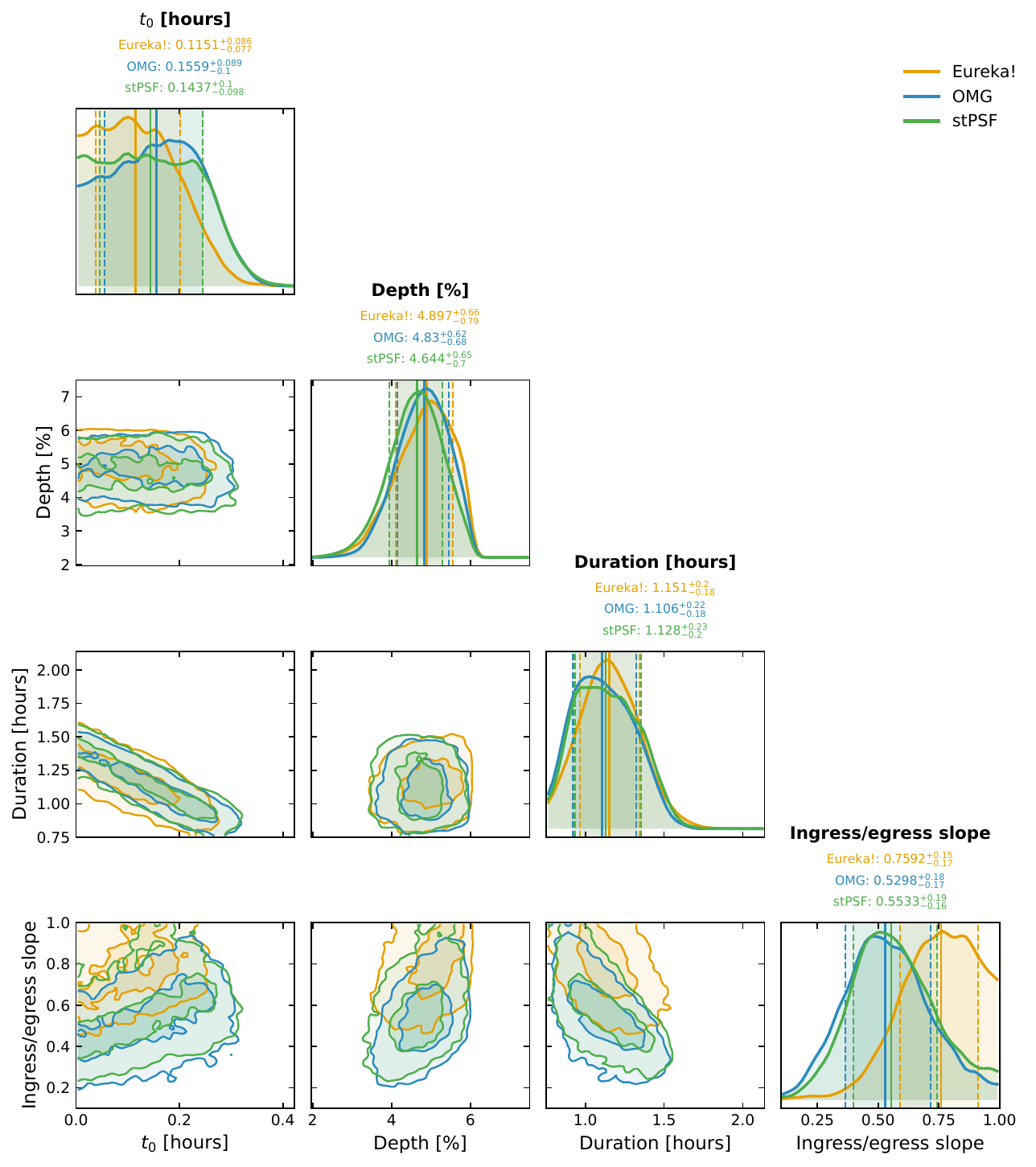}
        \par\smallskip
        \textbf{(d)} Visit 2, F250M
    \end{minipage}

    \caption{
    Comparison of the transit parameter posterior distributions from the GP+transit fits obtained using the \texttt{Eureka!}, \texttt{OMG}, and \texttt{stPSF} reductions of STORM~058. The left and right columns show the F162M and F250M results, respectively, and the top and bottom are Visit 1 and Visit 2, respectively. 
    }
    \label{fig:reduction-comparison-corner-plots}
\end{figure*}

\subsubsection{Significance of Event B}

Event B is located in Visit 1 and has a mid-time about 5 hours after the start of observations (see Figure \ref{fig:labeled_events}). Its depth is a few percent and its duration is just over one hour (note that this ``duration" is the full-width half-max of the transit fit [trapezoid model], which is approximately the mean of the more typically quoted $T_{14}$ and $T_{24}$ transit durations).

Event B is detected with $\Delta \ln Z = 5.09 \pm 0.14$ in the original F162M light curve from the full GO~8155 search.  In F250M the GP+transit fit finds the same candidate event with a mid-time consistent to within 8.9\,min and a comparable morphology (see Figure~\ref{fig:reduction-comparison-corner-plots}), but shows no model preference ($\Delta \ln Z = -0.22\pm0.14$) for the Visit~1, F250M light curve.
The \planetname{} Visit~1 light curves also contain a smaller transit-like event (see Section \ref{subsubsec:eventA}). If this additional short duration feature is not part of the host's variability, the GP may be partially absorbing it, which would reduce the sensitivity of the search to Event~B. We therefore subtract the model for Event~A and rerun the search on the Visit~1 light curves as a follow-up test. After removing Event~A, Event~B is recovered with $\Delta \ln Z = 8.46 \pm 0.13$ in F162M and $\Delta \ln Z = 1.47 \pm 0.14$ in F250M, increasing significantly the extent to which both bands favor the GP+transit model.

These tests all support the presence of event B. After removing Event~A, Event~B is detected with a likelihood ratio that is considered ``decisive evidence'' in F162M (as is also the case prior to removing Event~A) and ``substantial evidence'' in F250M based on the Jeffreys' scale for interpretation of Bayesian evidence \citep{Jeffreys1998}. The corresponding candidate event is recovered in the F250M band with a mid-time within 8.9\,min of the F162M event. Moreover, the matched filtering analysis yields a detection significance of $9.95\sigma$. Taken together, these results establish event B as a highly statistically significant transit-like signal.

\subsubsection{Significance of Event C}

Event C is a partial event at the start of Visit 2, with only its egress observed. Because the ingress is not observed, the event mid-time and duration are poorly constrained by this fitting method. 

Mirroring the analysis performed for event B, we find that the initial blind search across the full GO~8155 sample yielded $\Delta \ln Z = 12.65 \pm 0.14$ in F162M and $\Delta \ln Z = 9.12 \pm 0.13$ in F250M, providing decisive evidence in favor of the GP+transit model for both bands for Event~C. We again reran the Visit~2 light curves, this time after subtracting the smaller Event~D (see Section \ref{subsubsec:eventD}). This further increased the preference for the GP+transit model to $\Delta \ln Z = 15.22 \pm 0.14$ in F162M and $\Delta \ln Z = 11.02 \pm 0.14$ in F250M. In all cases, Event~C is detected with decisive evidence on the Jeffreys' scale \citep{Jeffreys1998} in both filters (before and after the small Event~D is removed).

The fits favor a depth of $\sim$5\%, but the depth posterior, particularly in the F162M band, extends to (and is truncated by) our $6\%$ upper bound on the depth prior in our search. Note that the purpose of this series of tests is only to determine the significance of the events, not to provide precise fits to the light curves \citep[precise fits are conducted by][]{Vanderburg2026}. We rerun the search with a broader depth prior specifically for the large F162M Visit~2 event to test whether the original upper bound had impacted the Bayesian evidence. We adopted a uniform depth prior of $d \sim \mathcal{U}(0.002,\,0.10)$. The resulting fit yields a depth of $7.4\pm0.4\%$ and substantially stronger evidence for the GP+transit model, with $\Delta \ln Z = 23.24 \pm 0.14$. Thus, adopting a more appropriate search prior for this large event only increases the support for the detection.

Event C was also independently recovered in both bands during our blind search, with fitted mid-times that were consistent to within $|\Delta t_0|=4.2$\,min. However, because we only observed the egress, this agreement should be interpreted as implying that the egress timing is consistent between the two bands. The matched filter analysis detects Event~C at $23.78\sigma$, indicating overwhelming statistical significance. Taken together, these results establish Event~C as a statistically significant transit-like signal.

We note that despite the event's extremely high statistical significance, it should be treated with additional caution due to the fact that it happens at the beginning of one of the visits and is apparently only a partial transit. Other spacecraft are known to show systematic effects at the beginning of observations that could possibly create signals like Event C. However, in this case, we find no evidence that this feature is a detector ramp effect or another systematic based on the checks performed in this paper and in \citet{Vanderburg2026}. Specifically, we do not see similar ramps in the hundreds of other light curves observed in GO~8155, and the egress is recovered independently in both bands, which have separate optical paths and different detectors.

\begin{table*}[t]
\centering
\caption{Significance of Transit-like Events}
\label{Eventsignficances}
\begin{tabular}{cccccc}
\tableline
Band &
Visit &
Event &
$\Delta \ln Z$ &
\shortstack{$|\Delta t_0|$ (min)\\($<10$\,min$?$)} &
\shortstack{Matched Filter\\S/N} \\
\tableline

\multicolumn{6}{c}{\textit{Evidence for two larger amplitude events}} \\
\tableline
F162M & 1 & B & $8.46 \pm 0.13$ & 8.9 ($\checkmark$) & 9.95$\sigma$ \\
F250M & 1 & B & $1.47 \pm 0.14$ &  &  \vspace{2mm}\\

F162M & 2 & C & $15.22^\dagger \pm 0.14$ & 4.2 ($\checkmark$) & 23.78$\sigma$ \\
F250M & 2 & C & $11.02 \pm 0.14$ &  &  \vspace{1mm}\\

\tableline
\multicolumn{6}{c}{\textit{Evidence for two smaller amplitude events}} \\
\tableline
F162M & 1 & A & $-1.03 \pm 0.13$ & 2.1 ($\checkmark$) & 4.13$\sigma$ \\
F250M & 1 & A & $-1.62 \pm 0.12$ &  &  \vspace{2mm}\\
F162M & 2 & D & $2.87 \pm 0.13$ & 53.9 ($\times$) & 4.74$\sigma$ \\
F250M & 2 & D & $0.03 \pm 0.13$ &  &  \\
\tableline
\end{tabular}\\
\vspace{1mm}
\hspace{15mm}$^\dagger$Increases to $\Delta \ln Z = 23.24 \pm 0.14$ with a $\mathcal{U}(0.002,\,0.10)$ depth prior
\end{table*}

\begin{figure}[]
\centering
\includegraphics[width=0.47\textwidth]{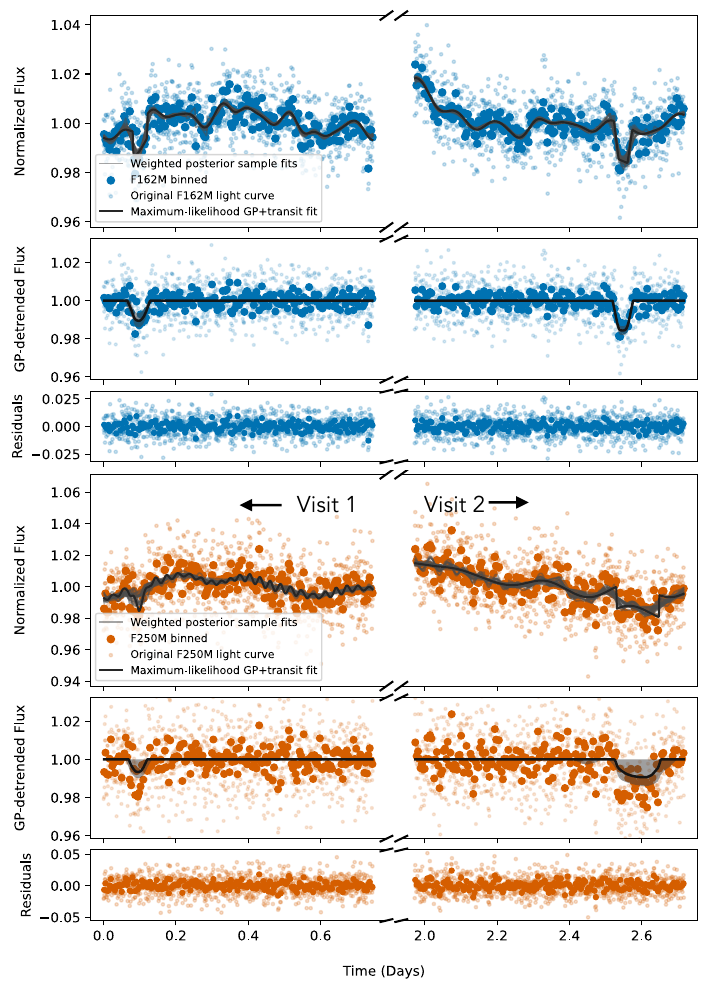}
\caption{Same as figure \ref{mainlc}, but showing the results of the second search with events B and C removed.}
\label{flattenedsearch}
\end{figure}

\subsection{Bayesian Model Comparison for the two weaker events (A and D)}\label{weakermodelcomparison}

Next we repeated the same analysis (e.g., using the same GP-only and GP+transit model comparison) for the two smaller transit-like dips that were visually identified by eye (A and D). We first subtract events B and C using the precise event models from \citet{Vanderburg2026} and conduct the analysis with those two larger events removed. The results of this second search are shown in Figure~\ref{flattenedsearch}. The search identifies both smaller events A and D correctly except for one occurrence of Event~D in F250M, Visit 2. 

\subsubsection{Significance of Event A}

\label{subsubsec:eventA}

Event A occurs right before Event B during Visit 1, and it has a depth of $\sim1\%$ with a somewhat shorter duration than event B. Our analysis recovers candidate events in both bands with fitted mid-times consistent to within $|\Delta t_0|=2.1$\,min, although the Bayesian evidence does not clearly favor the GP+transit model in either band. The matched filter analysis detects event A at a confidence of $4.13\sigma$. We find that two of our three diagnostics, specifically the agreement in fitted mid-time between the two bands and the matched filter detection, provide evidence for event A. Although the evidence is not as strong as for events B or C (as expected for a shallower and shorter-duration signal), we conclude that these results provide statistical support for the presence of this transit-like signal.

\subsubsection{Significance of Event D}
\label{subsubsec:eventD}

\begin{figure}[b]
\centering
\includegraphics[width=0.47\textwidth]{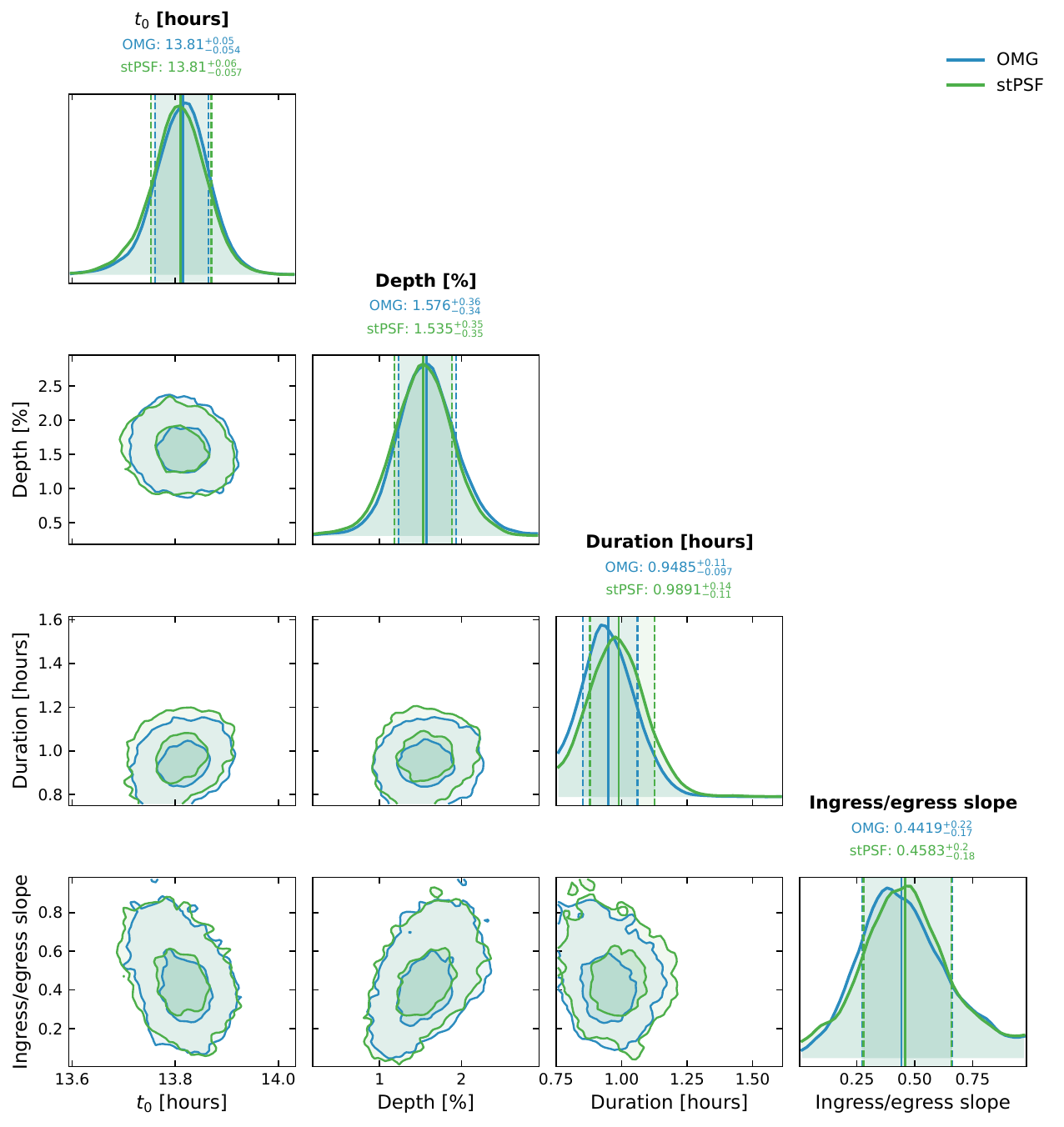}
\caption{Event D in Visit 2 of the F162M observations is detected with strong evidence for a GP+transit model ($\Delta\ln Z=2.87\pm0.13$). This figure illustrates the transit-model fit posterior for both the \texttt{OMG} and \texttt{stPSF} reductions.}
\label{Dcorner}
\end{figure}

Event D occurs toward the end of Visit~2 and it has a depth of approximately $1\%$. Both its depth and duration are similar to those of event A. Our Bayesian model comparison finds strong evidence for a GP+transit model in the Visit~2 F162M light curve, with $\Delta\ln Z=2.87\pm0.13$ (corner plot for event D, Visit 2, F162M is shown in Figure \ref{Dcorner}), however it does not recover the same counterpart in F250M, where there is no model preference and the fitted mid-time is inconsistent with our F162M event at the $\sim$1\,hr level. The matched-filter analysis, however, does recover event D at $4.74\sigma$. Thus, again, two of our three diagnostics (the strong preference for the GP+transit model in F162M and the matched-filter detection) provide evidence for event D. Although the evidence is still not as strong as for the deeper events B or C, these results provide statistical support for the presence of this transit-like signal.

We also note that events~A and D are notably similar in depth, duration, and morphology. If these events can be shown to be periodic repetitions of the same orbiting object, their recurrence would strengthen the case that both signals are astrophysical and statistically significant (e.g., the two matched-filter detections give a combined significance of $6.28\sigma$). This possibility is investigated in detail by \citet{Vanderburg2026}.

\section{Discussion and Conclusions} 
\label{sec:conclusion}

We present the discovery and investigation of the robustness and statistical significance of multiple short duration candidate occultations in the dualband NIRCam light curves of \planetname{}. Across the two GO~8155 visits, we identified four events (A--D). Events B and C are strongly supported by the present Bayesian model comparisons, recovered with a consistent midtime in both bands and detected at 10.0$\sigma$ and 23.8$\sigma$, using our match filtering technique. Events A and D are shallower and lower signal-to-noise, but still appear significant based on 2 out of 3 of these methods. If these two events with similar depth and duration are caused by the same object transiting, then they would have a combined significance using match filtering of 6.3$\sigma$. These occultation events are recovered by four independently developed aperture and PSF-based reductions, are not reproduced by simultaneously measured local background, and are not deemed attributable to an obvious resolved contaminant. \planetname{} is unique within the broader GO~8155 sample in that it exhibits multiple transit-like events, but without the large-amplitude or complex variability characteristics of the dipper sources \citep{Garza2026} whose light curves can also favor transit-like features.

Our characterization of the host planet based primarily on archival imaging photometry finds that the source has a well constrained \ce{H2O} abundance of log$_{10}$VMR $= -3.87^{+0.23}_{-0.20}$ and favors the presence of some IR excess within the system. The retrieval places tight constraints on the extinction constraining the $A_V$ to $6.46^{+1.88}_{-3.37}$, and places most of its inferred mass posterior in the planetary-mass regime, making \planetname{} a young, self-luminous planetary-mass object observed during the brief evolutionary window in which its intrinsic near-infrared emission enables direct searches for transiting satellites.

On the surface, the fact that we have detected statistically significant transit-like events on a very likely planetary-mass member of the Orion Nebula Cluster could imply the presence of exomoons orbiting STORM 58. However, apparent transits can be caused by many phenomena other than eclipses of low-mass companions on the host planet. There is a long history of transits of stars being caused by contamination from nearby sources \citep{Torres2004ApJ}, instrumental systematics \citep{Robnik2026arXiv}, a stellar-mass companion \citep{Shporer2017ApJL}, or other phenomena \citep{Bouma2020AJ}. Therefore, until all of these other scenarios can be conclusively ruled out (either by detection of the exomoons with a complementary method or by thoroughly ruling out all conceivable false positive scenarios), any putative objects transiting STORM 58 must remain candidates. A companion work in this issue \citep{Vanderburg2026} examines many of these scenarios in detail, and while they are able to rule out some false positive scenarios, others remain viable. Future observations will be needed to secure the exomoon interpretation of the STORM 58 light curve.

Despite the fact that we cannot yet conclusively confirm the presence of moons around STORM 58, the signals stand out in terms of both their statistical significance and the concrete predictions that can be made and falsified in order to test the exomoon hypothesis. 
This work has established that the statistical evidence for the observed events is robust. The question is, therefore, not {\it if} short-duration dimming events are present in the light curve, but rather {\it what} is causing them. This differs from some previous exomoon candidates, for which the candidate signal itself remains debated because of modest S/N or sensitivity to noise and residual systematics \citep[e.g.,][]{2018SciA....4.1784T,2019ApJ...877L..15K,2022NatAs...6..367K,2024NatAs...8..193H}.

Many previous exomoon candidates are also inherently challenging to follow up because of the nature of their detection. Microlensing candidates cannot be observed again in the same lensing configuration \citep{Bennett2014ApJ,Skowron_2014,Miyazaki_2018}, while indirect detections, such as possible outgassing signatures from moons orbiting hot Jupiters, can have other viable interpretations and currently lack an independent method of confirmation \citep{2019ApJ...885..168O}. Other candidates involve small perturbations of the transit signals from long-period exoplanets, where opportunities to observe another event may be separated by several years \citep{2018SciA....4.1784T,2022NatAs...6..367K}, and the appearance of the signal is expected to change orbit to orbit depending on the relative position of the two bodies at the time of transit. Future methods or observatories may ultimately be able to confirm or refute some of these candidates, but doing so can be challenging with existing observations and technology.

It is in this way that the \planetname{} signals differ most from previous exomoon candidates. Although non-exomoon explanations for the observed dips remain viable \citep{Vanderburg2026}, the exomoon hypothesis is comparatively straightforward to test with future observations. The events are high S/N, should recur on timescales of day(s) with consistent periodicities if they are transiting exomoons, and the event shapes should remain stable over long timescales. Future observations (which could be conducted at any time) can provide a direct, straightforward test of the exomoon hypothesis. Repeated back-to-back recovery at a consistent orbital ephemeris, with stable durations, depths, and morphologies of the events, would establish that the occulting sources are long-lived bodies on stable orbits, strongly disfavor transient dust clumps. Together with the false-positive constraints discussed in \citet{Vanderburg2026}, such recurrence would provide the evidence needed to confirm the exomoons.

\begin{contribution}
R.A. performed the initial reduction and light curve survey of the GO~8155 dataset with \eureka, discovered the \planetname{} occultation events, refined the \planetname{} \eureka reduction, carried out reduction diagnostics and instrumental false-positive tests, and wrote the text in sections \ref{sec:data_reduction} and \ref{sec:background} as well as other parts of the manuscript. M.J.W. performed the Bayesian model comparison analysis used to assess the significance of the candidate events and wrote a subset of the text in section \ref{sec:lc_analysis} and \ref{sec:stats}. M.A.L. conceived and led the broader GO~8155 survey, identified the candidate occultation events in the initial \planetname{} light curves, led the scientific development of the discovery analysis, performed the host-characterization analysis, developed the initial statistical analysis framework, produced several analysis figures and tables, and drafted or edited sections 1, 2 and 5-8. A.V. developed and performed the matched-filter significance analysis and independently re-reduced and analyzed the GO~8155 light curves (\texttt{OMG} pipeline), including \planetname{}, contributed substantially to the scientific interpretation of the data, and wrote portions of section \ref{sec:lc_analysis},  \ref{sec:stats} and \ref{sec:conclusion}. M.G. independently reduced the observations using \texttt{stPSF} based light curves which provided higher-precision light curves and independent validation of the observed events. A.M. characterized the rotational variability of the host. K.F. performed the astrometric and membership analysis.  The remaining authors contributed to scientific discussions, interpretation, and revisions of the manuscript.
\end{contribution}

\begin{acknowledgments}

The observations analyzed in this study were obtained with the
NASA/ESA/CSA \textit{James Webb Space Telescope} and retrieved from the
Mikulski Archive for Space Telescopes (MAST), maintained by the Space
Telescope Science Institute (STScI).  The GO~8155 data products used here are
available through
\dataset[DOI: 10.17909/96w0-ds39]{https://doi.org/10.17909/96w0-ds39}.
Supplementary JWST/NIRCam imaging of the Orion Nebula Cluster from
GTO~1256 was also incorporated into the photometric analysis and is archived
at
\dataset[DOI: 10.17909/qb1v-fc62]{https://doi.org/10.17909/qb1v-fc62}.

STScI is operated by the Association of Universities for Research in
Astronomy, Inc., under NASA contract NAS5--26555.  MAST support for these
data is provided by the NASA Office of Space Science through grant
NAG5--7584 and through additional grants and contracts.  The primary
observations are associated with JWST program GO~8155.  Financial support for
GO~8155 was provided by NASA through a grant administered by STScI, which is
operated by the Association of Universities for Research in Astronomy, Inc.,
under NASA contract NAS~5-03127.
A.M.M. Acknowledges the support of the European Research Council (ERC) Starting Grant (ExoPEA: 01164652).

This work made use of the VizieR catalogue-access service operated by the
Centre de Donn\'ees astronomiques de Strasbourg (CDS), France
(\url{https://doi.org/10.26093/cds/vizier}), as well as the SIMBAD database,
also maintained by CDS.  This research additionally made use of the NASA
Astrophysics Data System.

This research has used the NASA/IPAC Infrared Science Archive, which is funded by the National Aeronautics and Space Administration and operated by the California Institute of Technology.

AI-assisted tools (ChatGPT, OpenAI) were used for editorial support, refining LaTeX structure, and providing debugging guidance for \texttt{python} code. These tools did not contribute to any scientific analysis, data interpretation, or the generation of scientific results. All scientific content, methodology, and conclusions are the responsibility of the authors.

\end{acknowledgments}

\software{
\texttt{Eureka!} \citep{Bell2022};
\texttt{POSEIDON} \citep{MacDonald2017, MacDonald2023};
}

\facilities{JWST(NIRCam), MAST, ADS}

\clearpage
\appendix
\restartappendixnumbering

\section{Additional Data Reduction Materials}
\label{appendix:data_diagnostics}

This appendix provides supporting materials for the \eureka data reduction described in \autoref{subsec:data_reduction:eureka}. We present the parameter-by-parameter optimization history for the F162M and F250M \eureka reductions, descriptions for each of the optimized \eureka parameters, and a comparison of source-aperture radii to assess the robustness of the transit-like features against pointing-related systematics.

\subsection{\eureka Data Reduction}
\label{appendix:eureka_optimization}

\begin{figure}[t]
    \centering
    \includegraphics[width=0.99\linewidth]{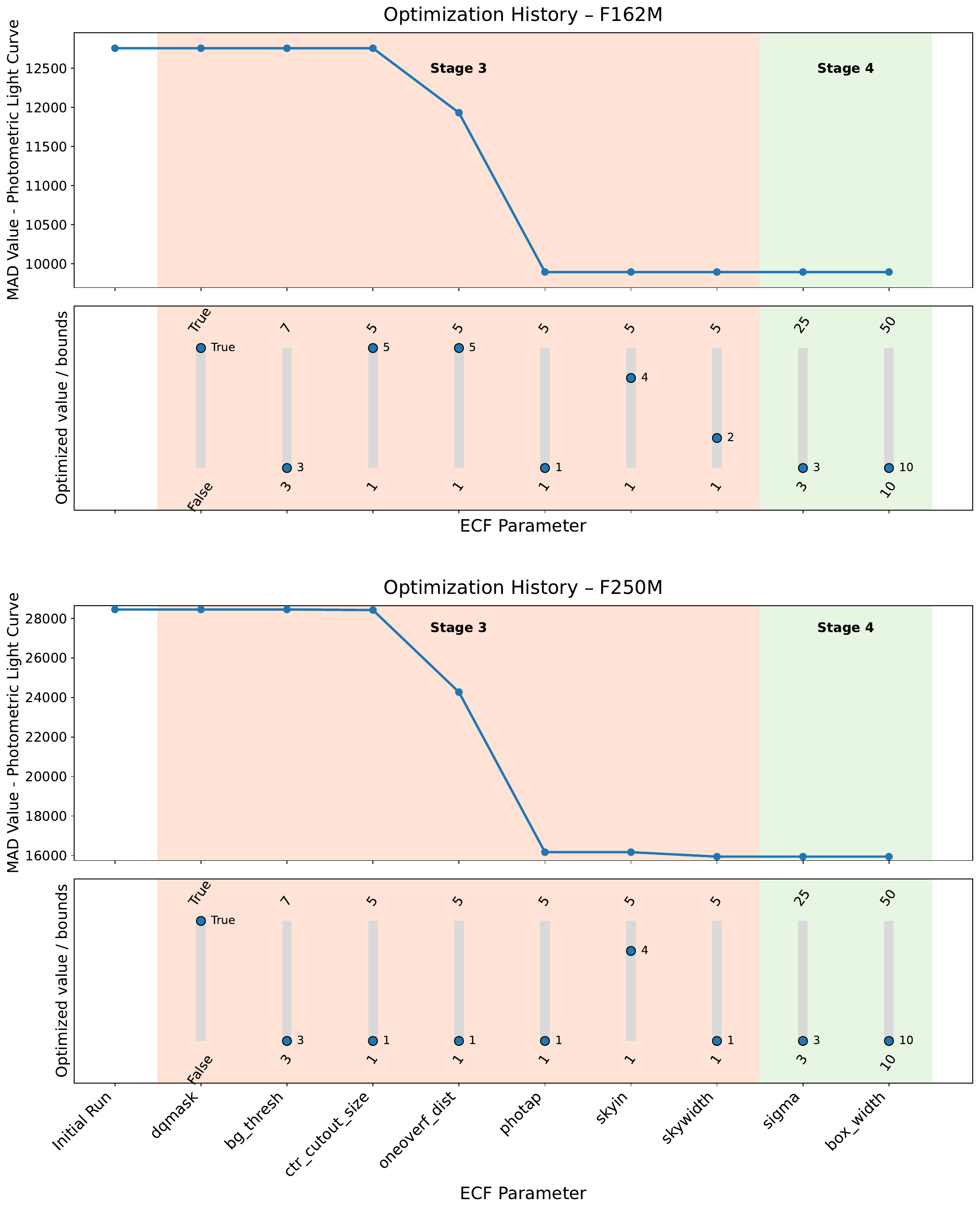}
    \caption{
    Optimization history for the F162M and F250M reductions.  The \texttt{Eureka!} optimizer varies the Stage~3 (orange) and Stage~4 (green) extraction settings parameter-by-parameter and scores each light curve created using its MAD value. The upper panels trace the resulting change in light curve MAD values throughout each filter's optimization, while the lower panels show the adopted value for each parameter relative to the range of ECF parameter values explored.
    }
    \label{fig:optimizerHistory}
\end{figure}

The \eureka Stage~3 and Stage~4 pipeline parameters were optimized independently for F162M and F250M. For each adjustable parameter, the prototype optimizer was evaluated across predefined bounds while holding the optimized and remaining settings fixed. The value producing the lowest MAD was adopted before proceeding to the next parameter.  Descriptions for each of the optimized parameters are provided in \autoref{tab:eureka_params}. Complete optimization histories and final adopted settings are shown in
\autoref{fig:optimizerHistory}.

\begin{figure*}[t]
    \centering
    \includegraphics[width=\textwidth]{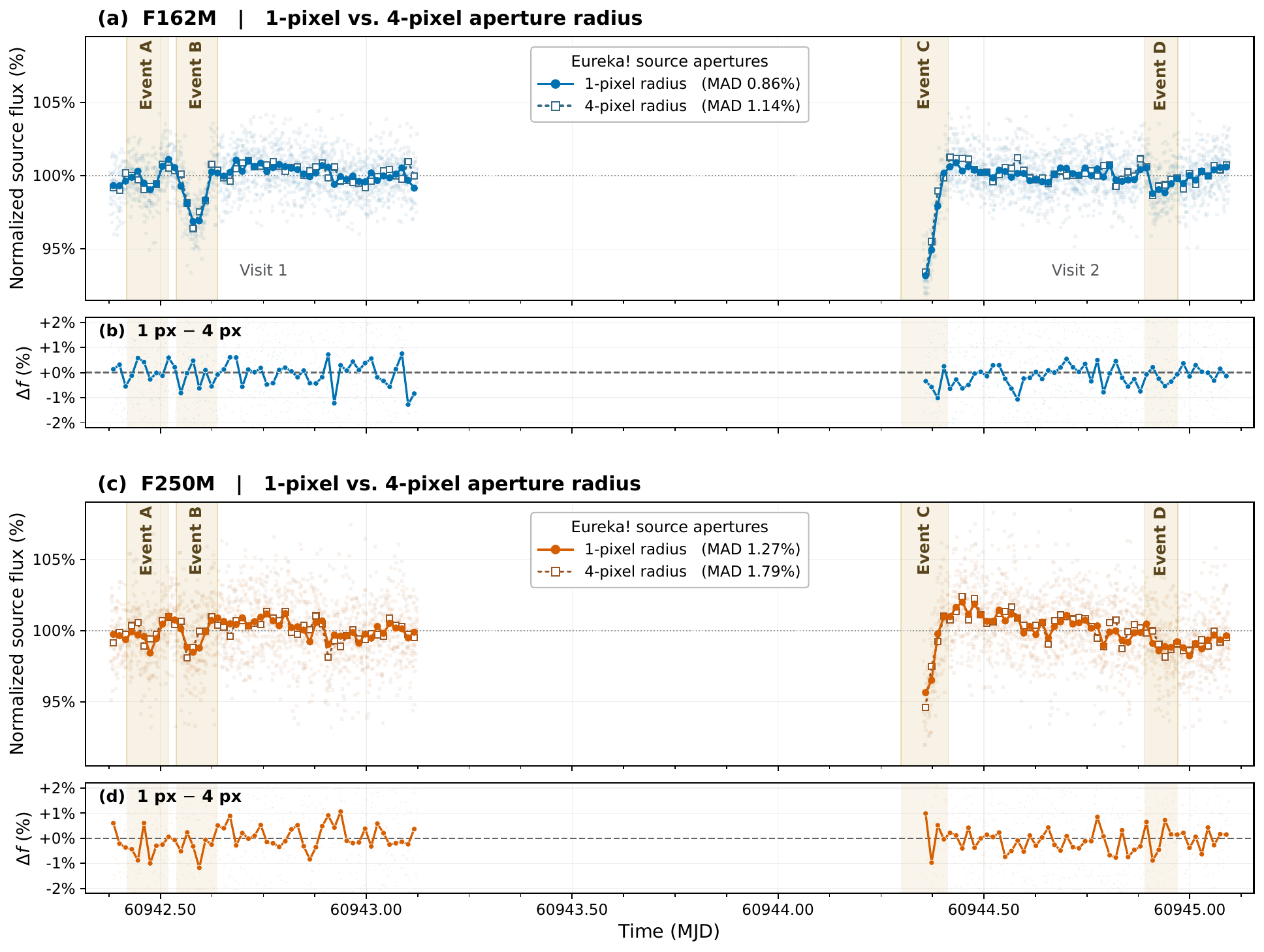}
    \caption{
        Source-aperture robustness test for \planetname{}. A comparison between 1-pixel and 4-pixel radius source apertures and their normalized flux photometric \eureka light curves from is provided in panels a and b. Filled circles and solid lines denote 1-pixel data, while open squares and dotted lines show the 4-pixel reduction data. Unbinned data are shown as transparent, smaller points while larger connected markers designate binned data (20 pts per bin). Panels (b) and (d) show the differences between the light curves, with $\Delta f(\%)=100\,[f_{1\,\mathrm{px}}-f_{4\,\mathrm{px}}]$, with differences expressed as a percentage of the normalized baseline. The transit-like events appear to persist with the larger aperture, disfavoring pointing-related flux losses specific to the 1-pixel aperture boundary as their sole explanation.
        }
    \label{fig:storm58_aperture_comparison}
\end{figure*}

To test the robustness of the light-curve morphology against
pointing-related systematics, we compare \eureka photometry
extracted using different source-aperture radii in
\autoref{fig:storm58_aperture_comparison}.

\vspace{1cm}

\begin{table*}[h!]
\centering
\caption{
Definitions of the \eureka parameters varied in the sequential optimization
shown in \autoref{fig:optimizerHistory}.
}
\label{tab:eureka_params}

\footnotesize
\renewcommand{\arraystretch}{1.18}
\setlength{\tabcolsep}{6pt}

\begin{tabular}{ll}
\tableline
ECF Parameter & Definition \\
\tableline

\multicolumn{2}{l}{\textit{Stage~3}} \\[0.4ex]

\texttt{dqmask}
&
\parbox[t]{0.70\textwidth}{
Boolean specifying whether pixels with data-quality flags are masked.
}
\\[1.0ex]

\texttt{bg\_thresh}
&
\parbox[t]{0.70\textwidth}{
Sigma thresholds for successive clipping passes performed along the time axis for each pixel in the background annulus.
}
\\[1.0ex]

\texttt{ctr\_cutout\_size}
&
\parbox[t]{0.70\textwidth}{
Number of pixels included on each side of the initial centroid during centroiding. The resulting centroiding region has a side length of \(2\,\texttt{ctr\_cutout\_size}+1\) pixels. Source positions measured using \texttt{mgmc} centroiding and a 2-D Gaussian estimator. 
}
\\[1.0ex]

\texttt{oneoverf\_dist}
&
\parbox[t]{0.70\textwidth}{
Half-width of the source-centered region excluded while estimating the row-by-row \(1/f\)-noise correction.
}
\\[1.0ex]

\texttt{photap}
&
\parbox[t]{0.70\textwidth}{
Radius of the circular photometric source aperture, in pixels.
}
\\[1.0ex]

\texttt{skyin}
&
\parbox[t]{0.70\textwidth}{
Inner radius of the local-background annulus, in pixels.
}
\\[1.0ex]

\texttt{skywidth}
&
\parbox[t]{0.70\textwidth}{
Outer radius of the local-background annulus, in pixels.
}
\\[1.0ex]

\tableline
\multicolumn{2}{l}{\textit{Stage~4}} \\[0.4ex]

\texttt{sigma}
&
\parbox[t]{0.70\textwidth}{
Sigma threshold used to identify outliers in the residuals of the extracted
one-dimensional photometric time series relative to its moving-mean
boxcar filter.
}
\\[1.0ex]

\texttt{box\_width}
&
\parbox[t]{0.70\textwidth}{
Width of the boxcar filter, in integrations, used to construct the moving-mean reference for outlier rejection.
}
\\

\tableline
\end{tabular}

\end{table*}

\FloatBarrier
\clearpage
\renewcommand\thefigure{\thesection.\arabic{figure}}    
\setcounter{figure}{0}

\clearpage

\bibliography{main, FFPexomoonsBib}

\end{document}